\documentclass[10pt]{article}
\usepackage[left=1.2in, right=1.2in, top=1in, bottom=1in]{geometry}
\usepackage[T1]{fontenc}
\usepackage{lmodern}

\usepackage{graphicx}
\usepackage{tikz}
\usetikzlibrary{decorations.pathreplacing}
\usepackage{amsmath,amsthm,amsfonts,amssymb}
\usepackage[numbers,sort&compress]{natbib}
\usepackage{subcaption}
\usepackage{microtype}
\usepackage{booktabs}
\usepackage{algorithm}
\usepackage{algpseudocode}
\usepackage{hyperref}
\hypersetup{
  colorlinks=true,
  linkcolor=blue,
  citecolor=blue,
  urlcolor=blue,
}

\newcommand{\Z}{\mathbb{Z}}
\newcommand{\R}{\mathbb{R}}
\newcommand{\E}{\mathbb{E}}

\newcommand{\ALG}{\mathrm{ALG}}
\newcommand{\OPT}{\mathrm{OPT}}
\newcommand{\EBF}{\mathrm{EBF}}

\newtheorem{theorem}{Theorem}
\newtheorem{lemma}{Lemma}
\newtheorem{proposition}{Proposition}
\newtheorem{numberedclaim}{Claim}

\theoremstyle{definition}
\newtheorem{example}{Example}

\begin{document}

\title{Maximizing Early Work on Identical Parallel Machines\\ via the Configuration LP}

\author{%
  Cristian Palma Foster\thanks{Supported by ONR MURI grant N000142412742.} \\
  Cornell University \\
  \texttt{cjp276@cornell.edu}
  \and
  Kevin Schewior\thanks{Supported in part by the Independent Research Fund Denmark, Natural Sciences, grant DFF-4283-00079B.} \\
  University of Cologne \\
  \texttt{k.schewior@uni-koeln.de}
  \and
  Jos{\'e} A. Soto\thanks{Supported by ANID-Chile via grants FB210005 and Fondecyt 1231669.} \\
  DIM and CMM (CNRS IRL2807), Universidad de Chile \\
  \texttt{jsoto@dim.uchile.cl}
}
\date{}

\maketitle

\begin{abstract}
In \emph{early work maximization}, indivisible jobs must be assigned to $m$ identical machines to maximize the total work completed before a common deadline.
Previous analyses for general $m$ compared against the natural assignment LP, whose integrality gap we show is $2(\sqrt{2}-1)\approx 0.828$.
We instead compare against the stronger \emph{configuration LP} to obtain improved and tight guarantees for the online problem.

Online, the best known uniform guarantee was $0.772$ by Extended Best Fit (EBF), and it was open whether the optimal ratio approaches $1$ as $m\to\infty$.
Using the dual of the configuration LP, we prove that EBF has asymptotic competitive ratio exactly $4/5$, and we design a better size-grouping algorithm achieving $(17+\sqrt{3})/22 \approx 0.851$, surpassing the natural LP gap.
We also prove a $9/10$ upper bound and show that the optimal deterministic and randomized ratios have the same limit as $m$ grows.

Offline, the Longest Processing Time First (LPT) rule was previously known to achieve $2(\sqrt{2}-1)\approx 0.828$ for general $m$ via the natural LP, and $11/12$ only for $m=2$.
We prove that LPT earns at least $11/12$ of the configuration LP value for every $m$, with equality for every even~$m$.

Finally, we consider the generalization to \emph{concave load balancing}, where each machine's return is a common nondecreasing concave function of its load.
We show that early-work guarantees of return-oblivious algorithms transfer to this model: LPT retains $11/12$, and List Scheduling achieves the optimal uniform ratio $3/4$ among deterministic return-oblivious online algorithms.
With access to the return function, we achieve the optimal deterministic ratio $(1+\sqrt{5})/4\approx 0.809$ on two machines.
\end{abstract}

\section{Introduction}

In \emph{early work maximization}~\citep{Chen2016LateWork,Jiang2024Online},
$n$ indivisible jobs with processing times $p_1,\ldots,p_n\geq0$
must be assigned to $m$ identical parallel machines.
The objective is to maximize the total work completed by a common deadline, including the processed portion of jobs that finish later.
With the deadline normalized to one, a machine receiving total load $L$
contributes $\min\{L,1\}$ units of early work.
The goal is to partition the jobs into sets $A_1,\ldots,A_m$ so as to maximize
\[
    \sum_{i=1}^{m}\min\!\left\{\sum_{j\in A_i}p_j,1\right\}.
\]

Early work captures the value of delivering part of a production order on time~\citep{Sterna2021}.
Similar limits arise from viewing time in video advertising~\citep{DBLP:conf/ijcai/SumitaKFF17}, local demand in food distribution~\citep{DBLP:journals/eor/BuismanHAB19,SengulOrgut03062017}, and the duration of low-carbon energy windows in computing~\citep{radovanovic2022carbon}.

Our primary focus is on the online version, in which jobs arrive one by one and must be assigned immediately and irrevocably upon arrival.
Existing approaches for small~$m$ need to handle divisibility and boundary effects that vanish as $m$ grows. Our main online results, therefore, target the asymptotic regime $m\to\infty$.

We also consider the more general \emph{concave load balancing problem}, in which a nondecreasing concave return function $f:\R_{\geq0}\to\R_{\geq0}$ is given, and the goal is to maximize $\sum_{i=1}^m f(\sum_{j\in A_i}p_j)$. When $f(L)=\min\{L,1\}$, we recover the early-work case. This model also captures the applications above when the deadline or capacity is a random variable $T$, since the expected return $f(L)=\E[\min\{L,T\}]$ is concave in the load $L$.

\subsection{Our Contribution}

\begin{table}[!ht]
\centering
\footnotesize
\setlength{\tabcolsep}{5pt}
\begin{tabular}{llll}
\toprule
Problem / Bound & Previous & Ours & Ref. \\
\midrule
\multicolumn{4}{l}{\textit{Online Early Work (general $m$)}} \\
Best lower bound & $0.772$ (EBF)~\citep{Jiang2024Online} & $0.851$ (Grouping, asymp.) & Thm.~\ref{thm:17_20}, Prop.~\ref{prop:upper} \\
EBF competitive ratio & $0.772$~\citep{Jiang2024Online} & $0.800$ ($4/5$, tight asymp.) & Thm.~\ref{thm:EBF} \\
Upper bound (det.\ \& rand.) & $\to 1$~\citep{Jiang2024Online} (det.) & $0.900$ ($9/10$, even $m$ \& asymp.) & Thms.~\ref{thm:online_ub}, \ref{thm:online_ub_odd} \\
\midrule
\multicolumn{4}{l}{\textit{Offline Early Work \& LP Relaxations}} \\
LPT approximation (general $m$) & $0.828$~\citep{Sun2025LPT}\textsuperscript{*} & $0.917$ ($11/12$, tight even $m$) & Thm.~\ref{thm:lpt} \\
Natural LP integrality gap & $\ge 0.828$~\citep{Sun2025LPT} & $0.828$ (exact) & Prop.~\ref{prop:natural_lp_gap} \\
Configuration LP gap & --- & $[0.917, 0.979]$ ($[11/12, 46/47]$) & Prop.~\ref{prop:configuration_lp_gap} \\
\midrule
\multicolumn{4}{l}{\textit{Concave Load Balancing}} \\
Offline LPT & --- & $0.917$ ($11/12$, tight) & Lem.~\ref{lem:concave_transfer}, Thm.~\ref{thm:lpt} \\
Online det.\ return-oblivious & --- & $0.750$ ($3/4$, opt.\ via LS) & Lem.~\ref{lem:concave_transfer}, Thm.~\ref{thm:oblivious_deterministic_ub} \\
Online det.\ with $f$ ($m=2$) & --- & $0.809$ (opt.) & Thm.~\ref{thm:golden_balancing} \\
Online upper bound (rand.) & --- & $0.889$ ($8/9$, uniform) & Thm.~\ref{thm:concave_ub} \\
\bottomrule
\end{tabular}
\caption{Comparison of our main guarantees with previous bounds for arbitrary~$m$. The exact values are $2(\sqrt{2}-1)\approx 0.828$, $(17+\sqrt{3})/22\approx 0.851$, and $(1+\sqrt{5})/4\approx 0.809$; for EBF ($\rho=6/5$), the finite-$m$ bound is $4/5 - 1/(15m)$. \textsuperscript{*}For $m=2$, \citet{Jiang2021LPT} proved the tight $11/12$ guarantee.}
\label{tab:results}
\end{table}

Table~\ref{tab:results} summarizes our main results.

\paragraph{Online Early Work.}
We first show that the optimal deterministic and randomized competitive ratios converge to the same limit as $m\to\infty$, so randomization offers no asymptotic advantage (Lemma~\ref{lem:competitive_ratio_equality}).
Previously, the best known upper bound approached one~\citep{Jiang2024Online}, leaving open whether $1-o(1)$ is achievable; we prove that this limit is at most $9/10$, with the bound already holding for every even $m$ (Theorems~\ref{thm:online_ub} and~\ref{thm:online_ub_odd}).

The best previously known guarantee, approximately $0.772$ for every number of machines, is due to \citet{Jiang2024Online}
and is achieved by \emph{Extended Best Fit} (EBF).\footnote{%
\citet{Chen2016LateWork} introduce \emph{Extended First Fit} (EFF); \citet{Jiang2024Online} use that name for their max-load variant. Following bin-packing terminology, we call this variant \emph{Extended Best Fit}.%
}
EBF assigns each arriving job to a most-loaded machine whose resulting load is at most a threshold $\rho$; if none exists, it uses a least-loaded machine.
Their analysis uses the natural assignment LP. We study this LP and prove that its integrality gap is exactly
$2(\sqrt2-1)\approx0.828$, matching the lower bound of
\citet{Sun2025LPT} (Proposition~\ref{prop:natural_lp_gap}).

We improve the analysis of EBF by proving that with threshold $\rho=6/5$ it is $(\frac{4}{5}-\frac{1}{15m})$-competitive for every $m\ge 2$ (Theorem~\ref{thm:EBF}), giving an asymptotic competitive ratio of exactly $4/5$; moreover, no fixed threshold yields a better asymptotic ratio.
Although the natural LP's gap does not rule out proving $4/5$ with that relaxation, our proof uses the dual of the stronger
\emph{configuration LP} to upper-bound $\OPT$.
This is the first use of this relaxation in the analysis of early work.

Our main positive result is a \emph{Grouping} algorithm with an asymptotic competitive ratio of $(17+\sqrt{3})/22\approx 0.851$ (Theorem~\ref{thm:17_20} and Proposition~\ref{prop:upper}), exceeding the integrality gap of the natural assignment LP.
Grouping initially places jobs of similar sizes together, ensuring that each class contributes at least a $(17+\sqrt{3})/22$ fraction of its volume in early work until all machines are occupied, after which it falls back to List Scheduling.
We again use the dual of the configuration LP to prove this guarantee.

\paragraph{Offline Early Work.}
Motivated by its simplicity, we analyze the \emph{Longest Processing Time First} (LPT) rule, which assigns jobs in nonincreasing order of size to a least-loaded machine.
For arbitrary $m$, LPT was previously known to achieve $2(\sqrt{2}-1)\approx 0.828$ against the natural LP~\citep{Sun2025LPT}, while the tight ratio $11/12$ was conjectured by \citet{Chen2020LPT} and proved only for $m=2$~\citep{Jiang2021LPT}.
We prove that LPT earns at least $11/12$ of the configuration LP value for every $m$, with equality for every even $m$ (Theorem~\ref{thm:lpt} and Proposition~\ref{prop:configuration_lp_gap}).
In particular, the integrality gap of the configuration LP is at least $11/12$, and we also give a $46/47$ upper bound (Proposition~\ref{prop:configuration_lp_gap}).

\paragraph{Concave Load Balancing.}
We show that early-work guarantees extend to this model for algorithms whose assignments do not depend on the return function $f$, which we call \emph{return-oblivious} (Lemma~\ref{lem:concave_transfer}).
The proof expresses concave returns as nonnegative linear combinations of early-work objectives at different deadlines.
This transfers the offline $11/12$ guarantee of LPT and the known online $3/4$ guarantee of \emph{List Scheduling} (LS)~\citep{Jiang2024Online}, which assigns each arriving job to a least-loaded machine.

Even when an online algorithm knows $f$ and may use randomization, we prove that no algorithm achieves a competitive ratio above $8/9$ uniformly over $m$ (Theorem~\ref{thm:concave_ub}).
We also prove that the uniform $3/4$ guarantee of LS is optimal among deterministic return-oblivious online algorithms, with the upper bound already holding for $m=2$ (Theorem~\ref{thm:oblivious_deterministic_ub}).
Finally, on two machines with access to $f$, we give a deterministic $(1+\sqrt{5})/4\approx 0.809$-competitive algorithm (Theorem~\ref{thm:golden_balancing}), matching the optimal deterministic ratio for early work~\citep{Chen2016LateWork}.

\subsection{Related Work}

\paragraph{Offline Early Work.}
\citet{Alon1998} give an efficient PTAS for concave load balancing under a multiplicative continuity condition satisfied by the return functions considered here.
\citet{Jansen2020} improve its dependence
on the approximation parameter.
For early work, \citet{Sterna2017} give a
PTAS for two machines, and \citet{Gyorgyi2020}
give a PTAS for arbitrary $m$, including cardinality constraints.
\citet{Chen2020FPTAS} give an FPTAS for fixed $m$,
with later improvements~\citep{Chen2022FPTAS,Li2024Schemes}.
Several works also analyze the simple LPT rule.
For two machines, \citet{Chen2020LPT} prove a $9/10$
guarantee and conjecture the tight value $11/12$, subsequently
established by \citet{Jiang2021LPT}.
For three machines, \citet{Zhou2022LPT} prove
a $13/15$ guarantee and give an instance with ratio $25/27$.
For arbitrary $m$, \citet{Sun2025LPT} establish a
guarantee of $2(\sqrt{2}-1)\approx 0.828$.

\paragraph{Online Early Work.}
For two machines, \citet{Chen2016LateWork} introduce
\emph{Extended First Fit} (EFF), which attains the optimal
deterministic competitive ratio of $(1+\sqrt{5})/4\approx 0.809$.
For arbitrary $m$, \citet{Jiang2024Online} establish
the tight uniform $3/4$ competitive guarantee of LS and give
a guarantee of approximately $0.772$ for EBF using the natural
assignment LP.

\paragraph{Late Work and Extensible Bin Packing.}
If $E$ denotes early work and $P$ the total processing time, total late
work is $P-E$.
In extensible bin packing, the number of bins is fixed, each bin has
initial capacity $B$, and the objective is to minimize
$\sum_i\max\{L_i,B\}=P+mB-E$.
Thus, all three problems have the same optimal assignments, although
their multiplicative guarantees require separate comparisons.
For extensible bin packing, an $\alpha$-approximation for early work implies a $(2-\alpha)$-approximation.
Our LPT theorem therefore recovers the tight $13/12$ guarantee of
\citet{DellOlmo1998Extensible}.
The converse transfer does not follow from the objective identity alone,
because the optimal extensible cost can be much larger than the optimal
early work. For late work, the optimum may be zero, so the same identity
does not give a uniform multiplicative guarantee.

\paragraph{Discounted Profit.}
\citet{DBLP:journals/dam/LiYXCSB25} consider a generalization of
early work in which each unit of late work earns a discounted profit
$\delta\in[0,1)$.
The resulting objective is $\delta P+(1-\delta)E$, corresponding to the concave return function
$f(L)=\delta L+(1-\delta)\min\{L,1\}$.
They prove a tight competitive ratio of $(3+\delta)/4$ for LS
and give an optimal online algorithm for two machines.
Since $P$ is at least the optimal early work, any early-work
guarantee of $\alpha$ implies a discounted profit guarantee of
$\delta+(1-\delta)\alpha$.
Our guarantee for LPT on early work therefore improves their approximation guarantee from $\delta+(1-\delta)2(\sqrt{2}-1)$ to $(11+\delta)/12$.
This bound is tight on the same instances as for early work,
where the optimal early work equals $P$.

\paragraph{Bin Packing.}
Classical bin packing minimizes the number of bins of fixed capacity,
whereas early work fixes the number of machines and rewards their total
utilization up to a deadline.
Extended First Fit and Extended Best Fit~\citep{Chen2016LateWork,Jiang2024Online}
adapt the corresponding bin packing rules \citep[see, e.g.,][]{Galambos2025} to early work.
They treat the $m$ machines as bins with a common capacity threshold
that may exceed the deadline, apply the original placement rule whenever
the job fits, and otherwise assign it to a least-loaded machine.
This transfers the placement rules to early work, while their competitive
guarantees require a separate analysis.

\paragraph{Configuration LP.}
Our configuration LP follows the pattern-based formulation of \citet{Gilmore1961CuttingStock}, with each configuration
specifying a set of jobs assigned to one machine.
It is also a special case of the configuration LP for maximum budgeted
allocation studied by \citet{DBLP:journals/mp/KalaitzisMNPS15},
where every player has budget equal to the common deadline and values
each job at its processing time.
For general maximum budgeted allocation, the natural assignment LP has integrality gap $3/4$~\citep{DBLP:journals/siamcomp/ChakrabartyG10}, whereas the configuration LP has gap strictly above $3/4$~\citep{DBLP:conf/soda/Kalaitzis16} and at most $2(\sqrt{2}-1)\approx 0.828$~\citep{DBLP:journals/mp/KalaitzisMNPS15}.
In our special case, the natural LP has gap $2(\sqrt{2}-1)\approx 0.828$, while the configuration LP gap lies in $[11/12, 46/47]$.
In bin packing, \citet{DBLP:journals/mp/FeketeS01}
use dual-feasible item weights to obtain lower bounds on the number of bins.
In our analysis, we choose dual weights tailored to the schedule produced by the algorithm.
These weights give an upper bound on the optimal early work without requiring the algorithm to solve the LP.

\paragraph{Randomization in Online Packing.}
In online multiple knapsack, items may be rejected, and the goal is to
maximize the total size packed into a fixed number of identical bins.
As in online early work, the optimal deterministic and randomized
competitive ratios converge to the same limit as the number of bins
grows. For multiple knapsack, this limit is
$1/(1+\ln 2)$~\citep{DBLP:journals/mst/CyganJS16,DBLP:conf/icalp/BienkowskiPP20}.

\paragraph{Fair Allocation.}
The concave model can also be viewed as allocating indivisible goods to
identical agents: job size is item value, machine load is the total value
of a bundle, and $f$ describes a common diminishing marginal value for
additional goods. Concavity favors transfers from larger bundles to
smaller ones, providing a welfare objective sensitive to inequality.
\citet{Barman2018} study the same greedy allocation as LPT for identical additive valuations, proving
envy-freeness up to any positively valued good and a guarantee of at least
$1/1.061$ of the optimal Nash social welfare.
Our guarantee instead concerns the sum of concave returns and holds
simultaneously for every common return function.

\paragraph{More General Allocation Models.}
\citet{Kell2023} study indivisible concave allocation
with agent-dependent functions and item values, obtaining guarantees
parameterized by the curvature of the functions.
Our valuations are monotone submodular, so the general guarantees for
submodular welfare maximization apply, including a $(1-1/e)$ offline
approximation~\citep{Vondrak2008} and a $1/2$ competitive ratio for online greedy~\citep{Lehmann2001}.
Our stronger guarantees exploit the common return function and the fact that each job has the same value on every machine.

\subsection*{Organization}
Section~\ref{sec:preliminaries} introduces the notation, the natural assignment LP (including its integrality gap), and the configuration LP.
Section~\ref{sec:online} presents our online results for early work: the $9/10$ upper bound and asymptotic equivalence of deterministic and randomized ratios (Section~\ref{sec:online_upperbound}), the tight analysis of EBF (Section~\ref{sec:online_ebf}), and the Grouping algorithm (Section~\ref{sec:grouping}).
Section~\ref{sec:lpt} gives the tight $11/12$ analysis of LPT and our bounds on the configuration LP integrality gap.
Section~\ref{sec:concave} extends the model to concave load balancing.

\section{Preliminaries}\label{sec:preliminaries}

We write $[k]=\{1,\ldots,k\}$ and $(x)_+=\max\{x,0\}$.
An instance consists of $n$ jobs with processing times $p_1,\ldots,p_n\ge0$ and $m$ identical machines.
For a set of jobs $S\subseteq[n]$, let $p(S)=\sum_{j\in S}p_j$.
An assignment $A=(A_1,\ldots,A_m)$ partitions the jobs among the machines, giving machine $i$ load $L_i=p(A_i)$.
We assume $n$ is unknown to an online algorithm.
For early work, we assume $p_j\in(0,1]$, since discarding zero-size jobs and truncating processing times at $1$ preserve the value of every assignment.

We write $\ALG(I)$ for the value obtained by the algorithm on $I$
and $\OPT(I)$ for the offline optimum.
An offline algorithm is an $r$-approximation, and an online algorithm
is $r$-competitive, if $\ALG(I)\ge r\OPT(I)$ for every instance $I$.
For randomized algorithms, we require
$\E[\ALG(I)]\ge r\OPT(I)$ for every fixed instance $I$.

Let $r_m$ be the largest such $r$ for instances on $m$ machines.
The \emph{uniform ratio} is $\inf_{m\ge1}r_m$, and the
\emph{asymptotic ratio} is $\lim_{m\to\infty}r_m$ when the limit
exists. An asymptotic guarantee of $r$ means
$\liminf_{m\to\infty}r_m\ge r$.
Unless stated otherwise, ratios are uniform.

\subsection{The Natural LP Relaxation} \label{sec:natural_lp}

Let $\mathrm{LP}(I)$ denote the optimal value of an LP relaxation on instance $I$.
For a maximization problem, its \emph{integrality gap} is the largest
$\alpha$ such that $\OPT(I)\ge\alpha\,\mathrm{LP}(I)$ for every
instance $I$. The natural assignment relaxation allows each job to be split among
machines.
Let $x_{ij}$ be the fraction of job $j$ assigned to machine $i$,
and let $y_i$ be the early work credited to machine $i$.
Using the normalized, truncated processing times, the relaxation is
\[
\max_{x,y\ge0}\Bigl\{\sum_{i=1}^m y_i \;\Bigm|\; \sum_{i=1}^m x_{ij}=1\ \forall j\in[n],\quad y_i\le\sum_{j=1}^n p_jx_{ij},\ y_i\le1\ \forall i\in[m]\Bigr\}.
\]
Requiring $x_{ij}\in\{0,1\}$ gives an exact formulation of early work.
The relaxation has value $\mathrm{LP}_{\mathrm{nat}} = \min\{m,p([n])\}$.
Indeed, both quantities bound its objective, and assigning a
$1/m$ fraction of each job to every machine attains their minimum.

\begin{proposition} \label{prop:natural_lp_gap}
The integrality gap of the natural LP relaxation for the early work problem is $2(\sqrt2-1)\approx0.828$.
\end{proposition}
\begin{proof}
The proofs of Lemmas 3--5 in \citet{Sun2025LPT}
give $\mathrm{LP}_{\mathrm{nat}}\le \frac{1+\sqrt2}{2}\,\mathrm{LPT}$.
Thus $\OPT\ge\mathrm{LPT}\ge 2(\sqrt2-1)\,\mathrm{LP}_{\mathrm{nat}}$,
which proves the lower bound.

For the matching upper bound, take $m$ machines and $n=\lfloor\sqrt2\,m\rfloor$ jobs of size $p=m/n$.
Their total size is $m$, so $\mathrm{LP}_{\mathrm{nat}}=m$.
Since $m\le n<2m$ and $1/2<p\le1$, an optimal assignment puts two
jobs on $n-m$ machines and one job on each of the remaining
$2m-n$ machines.
Indeed, a first job on a machine contributes $p$, a second contributes
$1-p$, and further jobs contribute nothing.
Consequently,
\[
    \frac{\OPT}{\mathrm{LP}_{\mathrm{nat}}}
    =\frac{(n-m)+(2m-n)m/n}{m}
    =\frac nm+\frac{2m}{n}-2
    \longrightarrow 2(\sqrt2-1)
\]
as $m\to\infty$, proving the upper bound.
\end{proof}

The earlier analyses of LPT~\citep{Sun2025LPT} and
EBF~\citep{Jiang2024Online} bound $\ALG/\mathrm{LP}_{\mathrm{nat}}$.
On instances where the LP value exceeds $\OPT$, this comparison
can give a smaller ratio than $\ALG/\OPT$.
By Proposition~\ref{prop:natural_lp_gap}, even an optimal assignment
cannot guarantee more than $2(\sqrt2-1)$ of the LP value uniformly
over $m$.

\subsection{The Configuration LP}\label{sec:configuration-lp}

A \emph{configuration} is a subset of jobs $C\subseteq[n]$ assigned to one machine, with value $v(C)=\min\{p(C),1\}$.
Every schedule is represented by $m$ configurations, one per machine, with each job appearing in exactly one configuration.
Let $x_C\in\Z_{\ge0}$ count the machines using configuration $C$.
Allowing fractional configuration counts gives the following relaxation, called the \emph{configuration LP}, and its dual:
\[
\begin{aligned}[t]
 \max_{x\ge0}\quad
 &\sum_{C\subseteq[n]} v(C)x_C\\
 \text{s.t.}\quad
 &\sum_{C\subseteq[n]} x_C\le m,\\
 &\sum_{C\ni j}x_C\le1 \quad\forall j \in [n],
\end{aligned}
\qquad
\begin{aligned}[t]
 \min_{\alpha,\beta\ge0}\quad
 &m\alpha+\sum_{j=1}^{n}\beta_j\\
 \text{s.t.}\quad
 &\alpha+\sum_{j\in C}\beta_j\ge v(C)
 \quad\forall C \subseteq [n].
\end{aligned}
\]
The inequalities allow unused machines and jobs without changing the integral optimum, since omitted jobs can be assigned without decreasing the value.
We denote the relaxation value by $\mathrm{LP}_{\mathrm{conf}}$.
Every schedule induces a feasible primal solution, and since $v(C)\le1$ and $v(C)\le p(C)$, we have $\OPT \leq \mathrm{LP}_{\mathrm{conf}} \leq \min\{m,p([n])\} = \mathrm{LP}_{\mathrm{nat}}$.

The dual assigns a common price $\alpha$ to each machine and a price $\beta_j$ to each job.
For every configuration, the price of one machine together with the prices of its jobs must cover its value.
By weak duality, any prices satisfying these constraints give $\OPT\le\mathrm{LP}_{\mathrm{conf}}\le m\alpha+\sum_{j=1}^{n}\beta_j$.

Without increasing its objective value, any dual-feasible solution can be modified so that $\alpha\le1$ and $\beta_j\le\min\{p_j,1-\alpha\}$ for every job $j$.
Indeed, since every configuration has value at most one, we may first cap $\alpha$ at one.
We may then cap each $\beta_j$ at $1-\alpha$, since a machine and a job at this price together cover the value of any configuration containing that job.
Finally, we may lower each $\beta_j>p_j$ to $p_j$ one at a time: for every configuration $C$ containing $j$, the remaining prices already cover $v(C\setminus\{j\})$, and adding $j$ increases the value by at most $p_j$.

\section{Online Algorithms for Early Work} \label{sec:online}
For online early work on $m\ge2$ identical machines, we first prove
a $9/10$ upper bound and show that the optimal deterministic and
randomized competitive ratios converge to the same limit.
We then show that $4/5$ is the best asymptotic competitive ratio
of EBF over all fixed thresholds.
Finally, our Grouping algorithm improves the asymptotic guarantee to $(17+\sqrt{3})/22 \approx 0.851$ by initially placing jobs of similar sizes together.

\subsection{A \texorpdfstring{$9/10$}{9/10} Upper Bound and Asymptotic Derandomization} \label{sec:online_upperbound}

We prove a $9/10$ upper bound for every even $m$, valid even
for randomized algorithms.
This is the first upper bound that remains bounded away from $1$
as $m$ grows.

\begin{theorem}\label{thm:online_ub}
For every even $m$, no online algorithm, even randomized, has competitive ratio greater than $9/10$ for the early work problem.
\end{theorem}
\begin{proof}
Let $m$ be even.
Consider two instances starting with $m$ jobs of size $2/3$.
Instance $I_1$ stops here, while $I_2$ continues with $m/2$ jobs of size $1$.
The optimum assigns the first $m$ jobs to distinct machines in $I_1$,
giving $\OPT_1=2m/3$.
In $I_2$, it pairs them on $m/2$ machines and assigns the unit jobs
to the rest, giving $\OPT_2=m$ (see Figure~\ref{fig:online_ub_optima} for both optimal schedules when $m=6$).

\begin{figure}[!ht]
\centering
\begin{minipage}[t]{0.48\textwidth}
    \centering
    \resizebox{\linewidth}{!}{%
\begin{tikzpicture}[scale=0.4]
    \draw[black, semithick, ystep=10] (0,0) grid (6,5);
    \draw[black, semithick, fill=lightgray] (0,0) rectangle (1,2);
    \draw[black, semithick, fill=lightgray] (1,0) rectangle (2,2);
    \draw[black, semithick, fill=lightgray] (2,0) rectangle (3,2);
    \draw[black, semithick, fill=lightgray] (3,0) rectangle (4,2);
    \draw[black, semithick, fill=lightgray] (4,0) rectangle (5,2);
    \draw[black, semithick, fill=lightgray] (5,0) rectangle (6,2);
    \node at (6.3,3) {$1$};
    \draw[dashed] (0,3) -- (6,3);

    \draw[black, semithick, ystep=10] (8,0) grid (14,5);
    \draw[black, semithick, fill=lightgray] (8,0) rectangle (9,4);
    \draw[black, semithick] (8,2) -- (9,2);
    \draw[black, semithick, fill=lightgray] (9,0) rectangle (10,4);
    \draw[black, semithick] (9,2) -- (10,2);
    \draw[black, semithick, fill=lightgray] (10,0) rectangle (11,4);
    \draw[black, semithick] (10,2) -- (11,2);
    \draw[black, semithick, fill=lightgray] (11,0) rectangle (12,3);
    \draw[black, semithick, fill=lightgray] (12,0) rectangle (13,3);
    \draw[black, semithick, fill=lightgray] (13,0) rectangle (14,3);
    \node at (14.3,3) {$1$};
    \draw[dashed] (8,3) -- (14,3);
\end{tikzpicture}}
    \caption{Optimal schedules on $I_1$ (left) and $I_2$ (right)
    for $m=6$.}
    \label{fig:online_ub_optima}
\end{minipage}\hfill
\begin{minipage}[t]{0.48\textwidth}
    \centering
    \resizebox{\linewidth}{!}{%
\begin{tikzpicture}[scale=0.4]
    \draw[black, semithick, ystep=10] (0,0) grid (6,5);
    \draw[black, semithick, fill=lightgray] (0,0) rectangle (1,4);
    \draw[black, semithick] (0,2) -- (1,2);
    \draw[black, semithick, fill=lightgray] (1,0) rectangle (2,4);
    \draw[black, semithick] (1,2) -- (2,2);
    \draw[black, semithick, fill=lightgray] (2,0) rectangle (3,2);
    \draw[black, semithick, fill=lightgray] (3,0) rectangle (4,2);
    \node at (6.3,3) {$1$};
    \draw[dashed] (0,3) -- (6,3);

    \draw[black, semithick, ystep=10] (8,0) grid (14,5);
    \draw[black, semithick, fill=lightgray] (8,0) rectangle (9,4);
    \draw[black, semithick] (8,2) -- (9,2);
    \draw[black, semithick, fill=lightgray] (9,0) rectangle (10,4);
    \draw[black, semithick] (9,2) -- (10,2);
    \draw[black, semithick, fill=lightgray] (10,0) rectangle (11,2);
    \draw[black, semithick, fill=lightgray] (11,0) rectangle (12,2);
    \draw[black, semithick, fill=lightgray] (11,2) rectangle (12,5);
    \draw[black, semithick, fill=lightgray] (12,0) rectangle (13,3);
    \draw[black, semithick, fill=lightgray] (13,0) rectangle (14,3);
    \node at (14.3,3) {$1$};
    \draw[dashed] (8,3) -- (14,3);
\end{tikzpicture}}
    \caption{Example schedules on $I_1$ (left) and $I_2$ (right)
    for $m=6$ and $k=2$.}
    \label{fig:online_ub_algorithm}
\end{minipage}
\end{figure}

Using the same random bits on both instances gives the same
assignments on their common prefix. Let $k$ be the number of
machines receiving at least two jobs from this prefix.
At most $m-2k$ machines receive exactly one job, so
$\ALG_1\le k+\frac23(m-2k)=\frac{2m}{3}-\frac k3$.
In $I_2$, at most $k+m/2$ machines end with load at least $1$,
and every other machine has load at most $2/3$.
Therefore, $\ALG_2\le k+\frac m2+\frac23(\frac m2-k)=\frac{5m}{6}+\frac k3$ (Figure~\ref{fig:online_ub_algorithm} illustrates the case $m=6$ and $k=2$).
Taking expectations and adding the two bounds gives
$\E[\ALG_1]+\E[\ALG_2]\le3m/2$.
The ratio of the sums is a weighted average of the two ratios, so
\[
\min_{j\in\{1,2\}}\frac{\E[\ALG_j]}{\OPT_j}
\le \frac{3m/2}{2m/3+m}
=\frac9{10}. \qedhere
\]
\end{proof}
For odd $m$, a similar construction bounds the competitive ratio by $\frac{9}{10}+\frac{3}{10(5m-2)}$, giving the same asymptotic upper bound.

\begin{theorem}\label{thm:online_ub_odd}
For every odd $m\ge3$, no online algorithm, even randomized, has competitive ratio greater than
$\frac{9}{10}+\frac{3}{10(5m-2)}$ for the early work problem.
\end{theorem}
\begin{proof}
Write $m=2r+1$.
Consider two instances starting with $2r$ jobs of size $2/3$.
Instance $I_1$ stops here, while $I_2$ continues with $r+1$ jobs of size $1$.
The optimum assigns the first $2r$ jobs to distinct machines in $I_1$, giving $\OPT_1=4r/3$.
In $I_2$, it pairs them on $r$ machines and assigns the unit jobs to the rest, giving $\OPT_2=2r+1$.

For any online algorithm, let $k$ be the possibly random number of machines receiving at least two jobs from the common prefix.
At most $2r-2k$ machines receive exactly one job, so $\ALG_1\le k+\frac23(2r-2k)=\frac{4r-k}{3}$.
In $I_2$, at most $k+r+1$ machines end with load at least $1$, and every other machine has load at most $2/3$.
Therefore, $\ALG_2\le k+r+1+\frac23(r-k)=\frac{5r+3+k}{3}$.

Taking expectations and adding the two bounds gives
$\E[\ALG_1]+\E[\ALG_2]\le3r+1$.
The ratio of the sums is a weighted average of the two ratios, so
\[
\min_{j\in\{1,2\}}\frac{\E[\ALG_j]}{\OPT_j}
\le \frac{3r+1}{4r/3+2r+1}
= \frac{9r+3}{10r+3}
= \frac{9m-3}{10m-4} = \frac{9}{10}+\frac{3}{10(5m-2)}.
\qedhere
\]
\end{proof}

The following lemma shows that, when computation is unrestricted, randomization cannot improve the optimal asymptotic competitive ratio.
The proof discretizes job sizes and reduces to a finite horizon, on which any randomized policy on $m$ machines is a distribution over finitely many deterministic policies.
With sufficiently many groups of $m$ machines, we simulate one policy per group on a common virtual job sequence, with the fraction of groups running each policy approximating its probability.
\begin{lemma}\label{lem:competitive_ratio_equality}
For online early work, the optimal competitive ratios for deterministic and randomized algorithms converge to the same limit as $m\to\infty$.
\end{lemma}
\begin{proof}
Let $d_m$ and $r_m$ denote the optimal deterministic and randomized
competitive ratios on $m$ machines, respectively. Since $d_m\le r_m$,
it suffices to show that
\[\liminf_{N\to\infty}d_N\ge\limsup_{m\to\infty}r_m.\]
Fix $m$ and $0<\rho<r_m$, and let $B$ be a randomized algorithm that
earns at least $\rho\,\OPT_m(I)$ in expectation on every fixed instance $I$.
Here $\OPT_m(I)$ denotes the optimal early work on $m$ machines.
We divide a larger set of machines into groups of $m$. Each group runs a
deterministic policy on the same virtual sequence of jobs. The fraction
of groups that use each policy approximates its probability under $B$.

\smallskip\noindent
\emph{A finite set of job sizes.}
Suppose first that all jobs have sizes in a finite set $S\subseteq(0,1]$.
Write $K=|S|$, and consider an instance $J$ on $M=qm$ machines.
Let $n_s$ be the number of jobs of size $s$ in $J$.
We first compare $\OPT_M(J)$ with what one group can earn.
For any sequence $V$ containing at least $\lfloor n_s/q\rfloor$ jobs of each
size $s\in S$, we claim that
\begin{equation}\label{eq:common-limit-configurations}
    \OPT_m(V)\ge \frac{1}{q}\OPT_M(J)-C,
\end{equation}
where $C$ depends only on $S$.

Let $L=\lceil 1/\min S\rceil$. In an optimal assignment of $J$, retain
only the first $L$ jobs on each machine that has more than $L$ jobs.
Each such machine still has load at least $1$, so the value is unchanged.
Let $C$ be the number of configurations with at most $L$ jobs from $S$.
If $z_c$ machines use configuration $c$,
take $\lfloor z_c/q\rfloor$ copies of $c$ in the group. This uses at most
$m$ machines. For each $s$, the number of jobs required is an integer
at most $n_s/q$, so $V$ contains enough jobs of every size. Rounding down
loses at most one unit of early work per configuration, which gives
\eqref{eq:common-limit-configurations}.

The same $L$ gives a finite horizon $H=mL$. Any $H$ jobs can fill all
$m$ machines by assigning $L$ jobs to each, so the optimum stays at $m$
thereafter.
On the finite input tree of depth $H$ over $S$, fixing the random bits of $B$ induces a distribution on finitely many deterministic policies.
Let $D$ be the number of policies of positive probability.
For each such policy of probability $w$, assign $\lfloor qw\rfloor$ groups to it.
Assign any of these policies to the remaining groups, and extend each
policy arbitrarily after $H$ jobs. Write $A_1,\ldots,A_q$ for the resulting
deterministic algorithms. For every fixed sequence $V$ over $S$,
\begin{equation}\label{eq:common-limit-policies}
    \sum_{i=1}^q A_i(V)\ge q\rho\,\OPT_m(V)-Dm.
\end{equation}
For $|V|\le H$, this follows by rounding the weighted sum
$q\,\E[B(V)]$, since each policy earns at most $m$.
For $|V|>H$, apply the bound to its first $H$ jobs. The optimum is already
$m$, and each $A_i$ can only gain early work on the remaining jobs.

The groups may receive their jobs in different orders. To apply
\eqref{eq:common-limit-policies} to a common sequence $V$, we form
batches of $q$ arrivals separately for each size. On the first arrival
of a batch of size-$s$ jobs, present one \emph{virtual} job of size $s$
to every $A_i$. Each $A_i$ chooses a machine in its group and updates
its virtual loads immediately. Assign the $i$th actual job of this batch
to the machine already chosen in group $i$. Thus every actual job is
assigned on arrival, even if the input ends before its batch is complete.
Figure~\ref{fig:common-limit-batches} illustrates the construction.
\citet{DBLP:journals/tcs/ChenYZ15} use a similar
batching idea in online bin packing, reserving positions for future
items of the same size.

\begin{figure}[htbp]
    \centering
\begin{tikzpicture}[x=0.49cm,y=0.30cm,line width=0.4pt,
    every node/.style={font=\scriptsize},
    occupied/.style={draw,fill=gray!35},
    reserved/.style={draw=black!60,dash pattern=on 1.4pt off 1pt}]
    \node[anchor=east] at (-0.23,7.05) {Arrival};
    \node[anchor=east] at (-0.23,5.55) {Virtual job};
    \foreach \g in {1,2,3}
        \node[anchor=east] at (-0.23,{2-5*(\g-1)}) {Group $\g$};

    \foreach \t/\physical/\virtual in
        {1/a/a, 2/b/b, 3/b/-, 4/b/-, 5/b/b, 6/a/-, 7/a/-}{
        \begin{scope}[shift={({3.05*(\t-1)},0)}]
            \node at (1,7.05) {$\t\;(\physical)$};
            \node at (1,5.55) {$\virtual$};

            \foreach \g/\opens/\arrives/\m/\lo/\hi/\job in {
                1/1/1/0/0/2/a, 1/2/2/0/2/3/b, 1/5/5/0/3/4/b,
                2/1/6/0/0/2/a, 2/2/3/0/2/3/b, 2/5/99/1/0/1/b,
                3/1/7/0/0/2/a, 3/2/4/1/0/1/b, 3/5/99/1/1/2/b}{
                \begin{scope}[shift={(\m,{-5*(\g-1)})}]
                    \ifnum\t<\opens\relax
                    \else
                        \ifnum\t<\arrives\relax
                            \draw[reserved] (0.09,\lo+0.07)
                                rectangle (0.91,\hi-0.07);
                            \node[text=black!55] at
                                (0.5,{(\lo+\hi)/2}) {$\job$};
                        \else
                            \draw[occupied] (0,\lo) rectangle (1,\hi);
                            \node at (0.5,{(\lo+\hi)/2}) {$\job$};
                        \fi
                    \fi
                \end{scope}
            }
            \foreach \g in {1,2,3}{
                \begin{scope}[shift={(0,{-5*(\g-1)})}]
                    \draw (0,0) -- (2,0);
                    \foreach \i in {0,1,2} \draw (\i,0) -- (\i,4.18);
                \end{scope}
            }
        \end{scope}
    }
\end{tikzpicture}
    \caption{Time runs from left to right, with one column per arrival.
    Each row shows a deterministic policy on two machines. All three policies
    see the same virtual sequence $(a,b,b)$, with $a=1/2$ and $b=1/4$.
    Filled blocks denote jobs already received and dashed outlines denote
    pending reservations. At arrival $5$, groups~$1$, $2$, and~$3$ assign
    the second virtual $b$ to machines of virtual load $a+b$, $0$, and $b$,
    respectively. Only group~$1$ receives the actual job at that step.
    }
    \label{fig:common-limit-batches}
\end{figure}
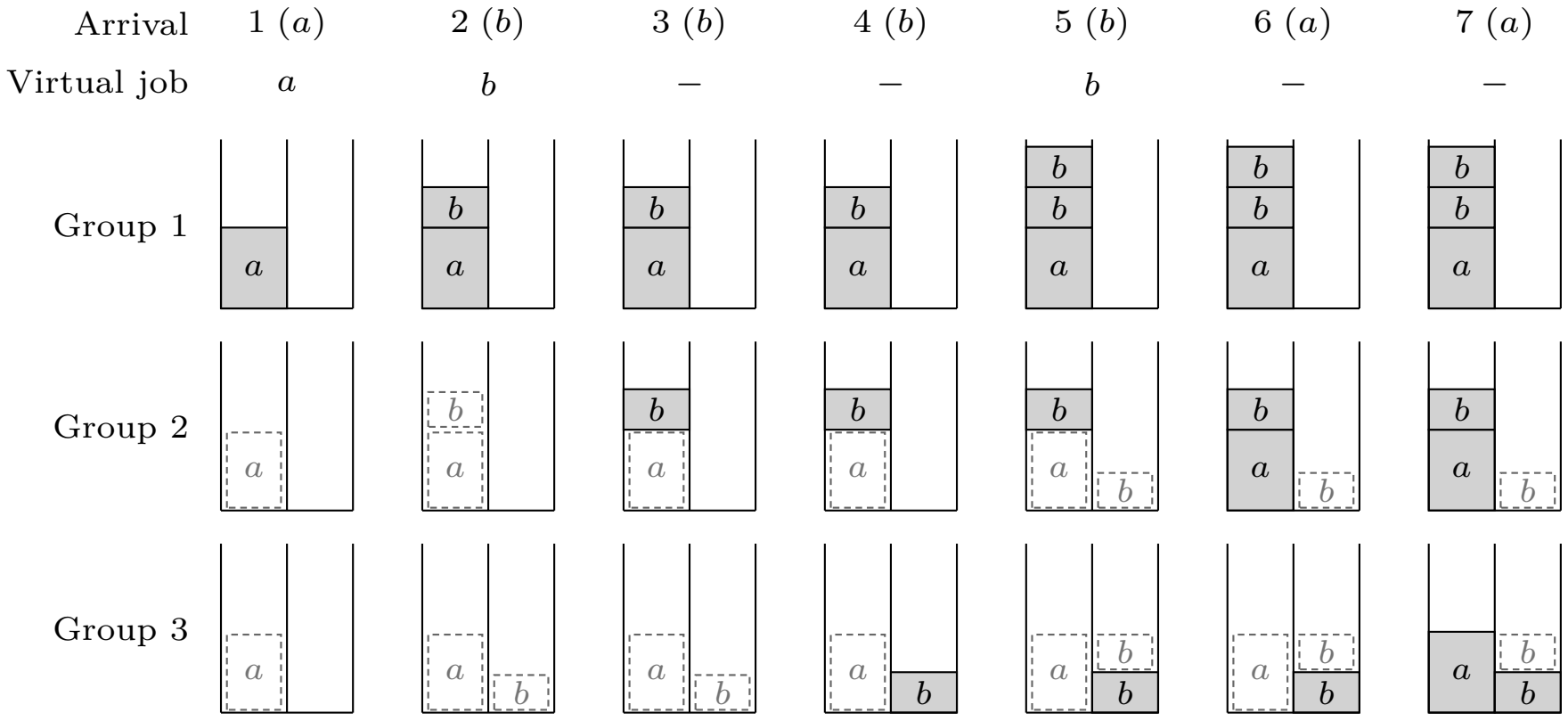

The virtual sequence contains $\lceil n_s/q\rceil$ jobs of each size $s$,
so \eqref{eq:common-limit-configurations} applies. When the input ends,
at most one batch of each size is incomplete. Across all groups, at most
$qK$ virtual placements are therefore missing from the actual assignment.
Each missing job costs at most one unit of early work. Combining
\eqref{eq:common-limit-configurations} and \eqref{eq:common-limit-policies}
and using $\rho\le1$, the resulting deterministic algorithm earns
\begin{equation}\label{eq:common-limit-finite}
    \ALG(J)\ge \rho\,\OPT_M(J)-q(C+K)-Dm.
\end{equation}

\smallskip\noindent
\emph{Arbitrary job sizes.}
Fix $0<\theta<1$. Given an instance $I$, we construct a sequence $J$
online. Round each job of size $p\ge\theta^2$ down to the largest
$s=\theta^2(1+\theta)^j\le p$, with $j$ a nonnegative integer.
Thus $s\ge p/(1+\theta)$. Collect jobs smaller than $\theta^2$ into
packets of nominal size $\theta$. When the first job of a packet arrives,
send a job of size $\theta$ to the algorithm for $J$. Assign all jobs
of this packet to the machine chosen on that first arrival, and close
the packet as soon as its volume reaches $\theta$.
Larger jobs are rounded and assigned as usual while a packet is open.
The rounded sizes together with $\theta$ form a finite set $S$ depending
only on $\theta$.

Each completed packet has volume in $[\theta,\theta+\theta^2)$.
Only the last packet can be open when the input ends.
Since the larger jobs were rounded down, the assignment on $I$ therefore earns at least $\ALG(J)-\theta$.

Fix an optimal assignment of $I$, and let $T_i$ be the tiny-job volume
on machine $i$. Keep its larger jobs at their rounded sizes and give it
$\lfloor T_i/((1+\theta)\theta)\rfloor$ nominal packets. There are enough
packets, since each contains at most $(1+\theta)\theta$ actual volume.
If the original load was $L_i$, the resulting load is at least
$L_i/(1+\theta)-\theta$. Capping at $1$ and summing gives
$\OPT_M(J)\ge\OPT_M(I)/(1+\theta)-M\theta$.
Together with \eqref{eq:common-limit-finite} and the online loss of
at most $\theta$, this gives, for $c=\rho/(1+\theta)$,
\begin{equation}\label{eq:common-limit-additive}
    \ALG(I)\ge c\,\OPT_M(I)-E,\qquad
    E=M\left(\theta+\frac{C+K}{m}+\frac{D}{q}\right)+\theta.
\end{equation}
Here $C$ and $K$ depend only on $\theta$, while $D$ may also depend
on $m$ and $B$.

\smallskip\noindent
\emph{Removing the additive error.}
Reserve an even number $k$ of the $N$ machines, with $0<k\le N-m$,
and run Next Fit among them: use the reserved machines in order, opening the next one whenever the
incoming job would bring the current load above $1$.
If a job would open machine $k+1$, run the algorithm satisfying~\eqref{eq:common-limit-additive}
on the suffix $I'$ starting with that job, using
$M=m\lfloor(N-k)/m\rfloor$ other machines. If this never happens,
the algorithm earns the entire volume.

Otherwise the prefix earns its full volume $P>k/2$, since each pair
of consecutive Next Fit machines has combined load greater than $1$.
Writing $O$ for the optimum on the full instance, we have
$P\le O\le P+\OPT_N(I')$. Moreover,
$\OPT_M(I')\ge(M/N)\OPT_N(I')$, since we can keep the $M$ machines
of largest early work in an optimal assignment of $I'$ and assign the
remaining jobs arbitrarily. As $cM/N\le1$, our algorithm earns at least
\[
    P+c\,\OPT_M(I')-E
    \ge \frac{cM}{N}\bigl(P+\OPT_N(I')\bigr)-E
    \ge \frac{cM}{N}O-E.
\]
Dividing by $O>k/2$ gives $d_N\ge cM/N-2E/k$. This bound also holds
when the input ends on the reserved machines.

Finally, set $k=2\lceil\sqrt{\theta}N/2\rceil$ and $q=\lfloor(N-k)/m\rfloor$,
so $M=qm$. For fixed $\theta,m$ and $B$, as $N\to\infty$ we have
$q\to\infty$, $M/N\to1-\sqrt{\theta}$, and $D/q\to0$. Substituting
\eqref{eq:common-limit-additive} and using $M\le N$ gives
\[
    \liminf_{N\to\infty}d_N
    \ge \frac{1-\sqrt{\theta}}{1+\theta}\,\rho
        -\frac{2}{\sqrt{\theta}}
            \left(\theta+\frac{C+K}{m}\right).
\]
Let $\rho\uparrow r_m$, take the limit superior as $m\to\infty$, and
then let $\theta\downarrow0$. Since $C$ and $K$ depend only on $\theta$,
this gives $\liminf_{N\to\infty}d_N\ge\limsup_{m\to\infty}r_m$.
\end{proof}

\subsection{Tight Analysis of Extended Best Fit} \label{sec:online_ebf}

We consider the \emph{Extended Best Fit} algorithm of \citet{Jiang2024Online}, denoted by $\EBF_m(\rho)$ when run on $m$ machines with threshold $\rho>0$.
Upon receiving a job of size $p$, the algorithm assigns it to a most-loaded machine $i$ satisfying $L_i+p\leq\rho$.
If no such machine exists, it assigns the job to a least-loaded machine.
We call this a \emph{fallback} assignment.
We show that the choice $\rho=6/5$ yields an asymptotic competitive ratio of $4/5$.
\begin{theorem}\label{thm:EBF}
For every $m\ge 2$, $\EBF_m(6/5)$ is $\left(\frac45-\frac{1}{15m}\right)$-competitive for the online early work problem.
\end{theorem}

To prove this result, we first establish a structural lemma.
\begin{lemma} \label{lem:structure}
Immediately before the first fallback:
\begin{enumerate}
    \item The loads of any two distinct machines sum to more than $6/5$.
    In particular, at most one machine has load at most $3/5$.
    \item At most two machines have load below $4/5$ and contain only jobs of size at most $3/5$.
    We call such a machine a singleton exception if it contains one job, and a multijob exception if it contains two or more.
    There is at most one exception of each type.
\end{enumerate}
\end{lemma}
The labels \emph{singleton exception} and \emph{multijob exception} remain attached to these machines throughout the execution.
We say that a machine is \emph{opened} when it receives its first job.
\begin{proof}
Every machine is nonempty, since the incoming job has size at most $1$ and we have a fallback.
For the first claim, consider any two machines.
The job that opened the later one did not fit on the earlier one within the threshold $6/5$.
Since loads only increase, their combined load exceeds $6/5$.
Thus either all loads exceed $3/5$, or one is at most $3/5$, forcing all others to exceed $3/5$.

The first claim gives at most one singleton exception.
Suppose two multijob exceptions exist, with $i$ opened before $i'$.
Let $p,q$ be the sizes of the first two jobs assigned to $i'$.
When $p$ arrives, $i$ has load greater than $6/5-p\ge3/5$.
Since both loads remain below $4/5$, we have $p>2/5$ and $q<4/5-p<2/5$.
Thus $q$ fits on $i$, whose load exceeds $3/5\ge p$, contradicting best fit.
\end{proof}

\begin{figure}[ht]
  \centering
\begin{tikzpicture}[x=5cm,y=3cm,font=\small,
  guide/.style={gray!65,densely dashed,line width=0.3pt},
  every node/.style={inner sep=2pt}]
  \pgfmathsetmacro{\wtau}{0.65}
  \pgfmathsetmacro{\wbreak}{1-\wtau}
  \pgfmathsetmacro{\wend}{2*(1-\wtau)}
  \pgfmathsetmacro{\wymax}{\wend+0.17}

  \draw[guide] (0,\wbreak) -- (\wbreak,\wbreak) -- (\wbreak,0);
  \draw[guide] (\wtau,0) -- (\wtau,\wbreak);
  \draw[guide] (0,\wend) -- (1,\wend) -- (1,0);

  \draw[->,line width=0.45pt] (0,0) -- (1.10,0) node[right] {$p$};
  \draw[->,line width=0.45pt] (0,0) -- (0,\wymax) node[above] {$w_\tau(p)$};

  \draw[line width=0.9pt,line cap=round,line join=round]
    (0,0) -- (\wbreak,\wbreak) -- (\wtau,\wbreak) -- (1,\wend);

  \node[below left] at (0,0) {$0$};
  \node at (\wbreak,-0.07) {$1-\tau$};
  \node at (\wtau,-0.083) {$\tau$};
  \node at (1,-0.07) {$1$};
  \node[left] at (0,\wbreak) {$1-\tau$};
  \node[left] at (0,\wend) {$2(1-\tau)$};
\end{tikzpicture}
  \caption{The weight function $w_\tau$ for $\tau\in(1/2,1)$.}
  \label{fig:weight}
\end{figure}
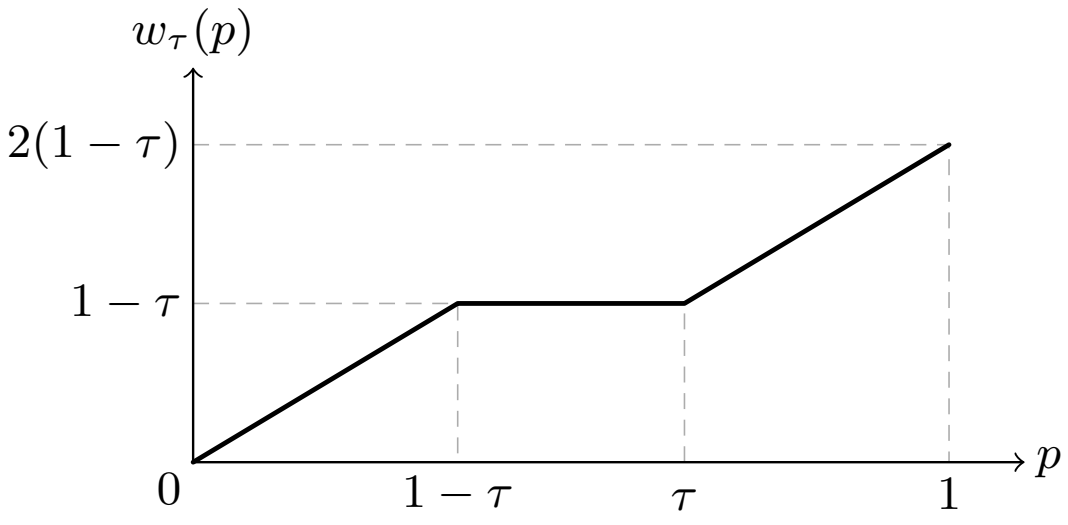

To prove Theorem~\ref{thm:EBF}, we use the following bound from the configuration LP dual.
\begin{lemma}\label{lem:dual_bound_opt}
For $\tau\in[1/2,1]$, let $w_\tau(p)=\min\{p,1-\tau\}+(p-\tau)_+$.
Then
\[\OPT\le(2\tau-1)m+\sum_j w_\tau(p_j).\]
\end{lemma}
Figure~\ref{fig:weight} illustrates the weight function $w_\tau$.

\begin{proof}
Set $\alpha=2\tau-1$ and $\beta_j=w_\tau(p_j)$.
Consider a configuration $C$.
If it contains at most one job larger than $1-\tau$, only that job
can have weight below its size, by at most $2\tau-1$.
Thus $\alpha+\sum_{j\in C}\beta_j\ge p(C)\ge v(C)$.
Otherwise, at least two jobs have weight at least $1-\tau$, giving
$\alpha+\sum_{j\in C}\beta_j\ge(2\tau-1)+2(1-\tau)=1\ge v(C)$.
Hence the solution is dual feasible, and the bound follows by weak duality.
\end{proof}

\begin{proof}[Proof of Theorem~\ref{thm:EBF}]
If $\ALG \ge \frac{4}{5}m$, the claim follows from $\OPT\le m$.
If no fallback occurs, every final load is at most $6/5$, so $\ALG \ge \frac{5}{6} p([n])\ge \frac{5}{6} \OPT$.
Henceforth assume that a fallback occurs and $\ALG<\frac{4}{5}m$.

Immediately before the first fallback, every machine other than its recipient has load greater than $3/5$: it is at least as loaded as the recipient, and their combined load exceeds $6/5$ by Lemma~\ref{lem:structure}.
The fallback raises the recipient's load above $6/5$.
Thus the minimum final load $t$ satisfies $\frac35<t<\frac45$.
Every fallback raises a load of at most $t$ above $6/5$, after which its recipient receives no further jobs.

Call a machine \emph{low}, \emph{high}, \emph{covered}, or \emph{fallback} according to whether its final load lies in $[t,4/5)$, $[4/5,1)$, $[1,6/5]$, or $(6/5,\infty)$, respectively.
Let $\ell,h,c,f$ denote the respective numbers of machines.
Let $L_i$ denote the final load of machine $i$.
The total excess loads of low machines above $t$ and high
machines above $4/5$ are, respectively,
\[E_\ell = \sum_{i \text{ low}}(L_i-t), \qquad E_h = \sum_{i \text{ high}}\left(L_i-\frac45\right).\]
See Figure~\ref{fig:classification} for an example of the machine classes and their excess loads.
The algorithm's value decomposes as
\begin{equation} \label{eq:value_decomposition}
    \ALG=t\ell+\frac45h+c+f+E_\ell+E_h.
\end{equation}
Relative to a value of $4/5$ per machine, each low machine has deficit at most $4/5-t<1/5$, each covered or fallback machine has surplus $1/5$, and high machines have nonnegative surplus.
Since $\ALG<4m/5$, the total deficit exceeds the total surplus, so $\ell>c+f$.

\begin{figure}[ht]
  \centering
\begin{tikzpicture}[x=0.8cm,y=3cm,scale=0.65,font=\small,
  every node/.style={inner sep=2pt}]
  \def\tlevel{0.6}

  \foreach \x/\load/\base in {
    0/0.60/\tlevel,1/0.62/\tlevel,
    2/0.68/\tlevel,3/0.74/\tlevel,
    4/0.86/0.8,5/0.92/0.8,
    6/1.10/1.10,7/1.16/1.16,
    8/1.25/1.25,9/1.27/1.27,10/1.29/1.29}{
    \fill[lightgray] (\x,0) rectangle (\x+1,\load);
    \fill[gray] (\x,\base) rectangle (\x+1,\load);
    \draw[black,semithick]
      (\x,1.60) -- (\x,0) -- (\x+1,0) -- (\x+1,1.60);
    \draw[black,semithick] (\x,\load) -- (\x+1,\load);
  }

  \foreach \x/\before in {8/0.52,9/0.54,10/0.56}{
    \draw[black,semithick,fill=black!12]
      (\x,\before) rectangle (\x+1,{\before+1});
  }

  \foreach \height/\label in {0.6/t,0.8/{\frac45},1/1,1.2/{\frac65}}{
    \draw[black!65,dashed,thin]
      (-0.15,\height) -- (11.15,\height);
    \node at (-0.4,\height) {$\label$};
  }

  \node at (2.5,0.90) {$E_\ell$};
  \draw[->,thin] (2.88,0.88) -- (3.5,0.70);
  \node at (4.5,1.08) {$E_h$};
  \draw[->,thin] (4.86,1.06) -- (5.5,0.86);

  \foreach \startx/\endx/\classlabel/\classcount in {
    0/4/low/\ell,4/6/high/h,
    6/8/covered/c,8/11/fallback/f}{
    \draw[decorate,
      decoration={brace,mirror,amplitude=4pt},semithick]
      (\startx+0.04,-0.035) -- (\endx-0.04,-0.035)
      node[midway,below=6pt,align=center]
        {\classlabel\\$\classcount$};
  }

  \pgfresetboundingbox
  \path[use as bounding box]
    (-0.62,-0.37) rectangle (11.15,1.60);
\end{tikzpicture}
  \caption{Schematic illustration of the four machine classes for $3/5<t<4/5$. Dark regions represent the excess loads $E_\ell$ and $E_h$, and the lightest blocks are fallback jobs.}
  \label{fig:classification}
\end{figure}
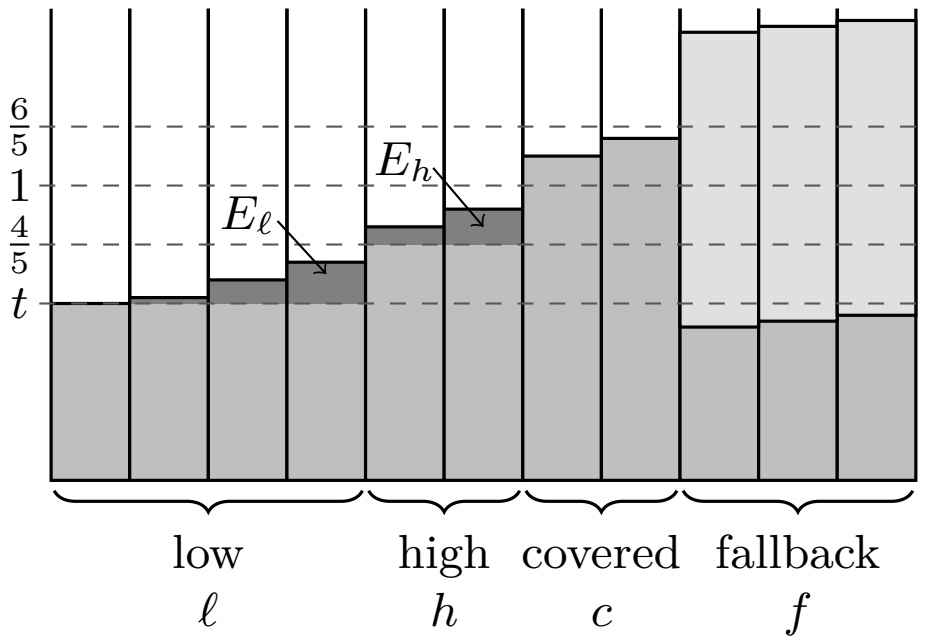

Every low or fallback machine has load below $4/5$ immediately before the first fallback.
By Lemma~\ref{lem:structure}, any such machine other than the singleton and multijob exceptions therefore has a nonfallback job larger than $3/5$.
The singleton exception, if present, is uniquely least loaded at that time, so it receives the first fallback and no further jobs.

To apply the dual configuration LP bounds from Lemma~\ref{lem:dual_bound_opt} with $\tau=3/5$, we bound the total weight contributed by each machine class.
These weights satisfy $w_{3/5}(p)\le\min\{p,4/5\}$ and $w_{3/5}(p)=p-1/5$ for $p>3/5$.
A nonexceptional low machine $i$ therefore contributes at most $L_i-1/5$.
A nonexceptional fallback machine contributes at most $t-1/5$ from its nonfallback jobs and at most $4/5$ from its fallback job.
The singleton exception satisfies the same bound, since its nonfallback weight is at most $2/5<t-1/5$.
Covered machines contribute at most $6/5$ each, and high machines contribute at most their loads.

Summing these bounds over all machines deducts $1/5$ for each low or fallback machine.
If there is a multijob exception, and it ends up as a low or fallback machine, the $1/5$ deduction is not guaranteed.
We therefore apply it to one fewer low or fallback machine, adding $1/5$ to the total weight bound.
Summing the class contributions and applying Lemma~\ref{lem:dual_bound_opt} yields
\[\OPT \le \frac{1}{5}m + t\ell + E_\ell - \frac{1}{5}\ell + \left(t+\frac{3}{5}\right)f + \frac{6}{5}c + \frac{4}{5}h + E_h + \frac{1}{5}.\]
Using the value decomposition from Equation~\eqref{eq:value_decomposition}, we obtain
\begin{equation} \label{eq:ebf-first-opt}
\OPT\le\ALG+\frac25c+\left(t-\frac15\right)f +\frac15h+\frac15.
\end{equation}

Since $\ell\ge f$ and $t>3/5$,
$\ALG\ge t\ell+\frac45h+c+f \ge\frac35m+\frac25c+\left(t-\frac15\right)f+\frac15h$.
Together with Equation~\eqref{eq:ebf-first-opt}, this gives
$\OPT\le2\ALG-3m/5+1/5$.
Rearranging and using $\OPT\le m$, we conclude that
$\ALG\ge\frac12\OPT+\frac{3m-1}{10} \ge \left(\frac45-\frac1{10m}\right)\OPT$.
This already proves the asymptotic $4/5$ guarantee.
The remainder of the proof sharpens the finite-$m$ correction from $\frac{1}{10m}$ to $\frac{1}{15m}$.

The $\frac{1}{10m}$ correction arises from the last $1/5$ in Equation~\eqref{eq:ebf-first-opt}.
If this term can be omitted, the same calculation gives $\ALG \ge \frac45 \OPT$, proving the theorem.
The term is unnecessary if there is no multijob exception or if it ends up as a high or covered machine.
A high machine containing a job larger than $3/5$ also offsets this term, since its weight is at most its load minus $1/5$.
Henceforth assume that the multijob exception exists and ends up as a low or fallback machine, and that every job on a high machine has size at most $3/5$.

Using the value decomposition from Equation~\eqref{eq:value_decomposition} and $\ell-f\ge1$, Equation~\eqref{eq:ebf-first-opt} gives
\[ \OPT \le 2\ALG-\frac35m+\frac15 -\left(t-\frac35\right)(\ell-f)-E_\ell-E_h \le 2\ALG-\frac35m+\frac45-t-E_\ell.\]
If $t+E_\ell\ge2/3$, this yields $\OPT\le2\ALG-3m/5+2/15$, and so
$\ALG \geq \left(\frac45 - \frac{1}{15m}\right)\OPT$, proving the theorem in this case.

It remains to consider $t+E_\ell<2/3$, which implies $3t+E_\ell<2$.
Notice that $t+E_\ell$ bounds the nonfallback load of any low or fallback machine, since every fallback machine had load at most $t$ before its fallback and every low machine contributes its excess over $t$ to $E_\ell$.
\begin{numberedclaim} \label{claim:high_excess}
Suppose the multijob exception ends up as a low or fallback machine
and every job on a high machine has size at most $3/5$.
If $3t+E_\ell<2$, then every high machine has final load greater than $t+1/5$.
Consequently, $E_h\ge\left(t-\frac35\right)h$.
\end{numberedclaim}
\begin{proof}
Let $L < 4/5$ be the nonfallback load of the multijob exception, and fix a high machine $i$.
We show that $L_i>6/5-L/2$ by considering which machine opens first.

If machine $i$ opens before the exception, let $p,q$ be the sizes of the first two jobs assigned to the exception.
When $p$ arrives, the load of $i$ exceeds $6/5-p\ge3/5\ge p$.
Thus best fit would also prefer $i$ for $q$ if it fit.
Both jobs therefore fail to fit on $i$, so $L_i>\frac65-\min\{p,q\}$.
Since the minimum is at most $\frac{p+q}{2} \leq \frac{L}{2}$, we obtain $L_i > \frac65-\frac L2$.

If machine $i$ opens after the exception, let $p,q$ be the sizes of the first two jobs assigned to $i$.
When $p$ arrives, the load of the exception exceeds $6/5-p\ge3/5\ge p$.
While $i$ contains only $p$, it prevents a fallback on the exception, and best fit would prefer the exception
for $q$ if it fit.
Thus both jobs fail to fit there while its load is at most $L$, giving $p,q > 6/5-L$.
Hence $L_i\ge p+q>12/5-2L>6/5-L/2$, where the last inequality uses $L<4/5$.

In either case, $L_i>6/5-L/2>t+1/5$, since $L\le t+E_\ell<2-2t$.
Summing the excess above $4/5$ over all high machines gives $E_h\ge(t-\frac35)h$.
\end{proof}

We next obtain a second bound on the optimum value, applying Lemma~\ref{lem:dual_bound_opt} with $\tau=t$.
\begin{numberedclaim} \label{claim:second_opt_bound}
If $3t+E_\ell<2$, then
$\OPT\le \ALG+\left(2t-\frac45\right)c +(1-t)f+(2t-1)(h+1)$.
\end{numberedclaim}
\begin{proof}
Consider the weights given by $w_t$.
Write $r=1-t$, and let $W_t$ denote the total weight of nonfallback jobs on low and fallback machines.
To bound $W_t$, track only low and fallback machines as jobs arrive, removing each fallback machine immediately before its fallback.
Let $i$ be the first tracked machine to open.

We show that the nonfallback jobs on machine $i$, together with subsequent jobs of size below $r$ on the others, occupy pairwise disjoint vertical intervals (see Figure~\ref{fig:disjoint_vertical} for an example).
By assumption, every tracked load is at most $t+E_\ell<2r$, so jobs of size at most $r$ fit on every tracked machine, since $3r<6/5$.
Hence every tracked machine other than $i$ opens with a job larger than $r$.
Before the second tracked machine opens, all tracked jobs go to $i$.
When it opens, the load of $i$ exceeds $6/5-2r>r$.
Thereafter, every nonempty tracked machine has load greater
than $r$, so every nonopening tracked job has size below
$r$ and goes to a most-loaded tracked machine.
Since the maximum tracked load never decreases, even when a least-loaded machine is removed, the nonfallback jobs
on $i$ and the jobs of size below $r$ on the other tracked machines occupy pairwise disjoint vertical intervals.

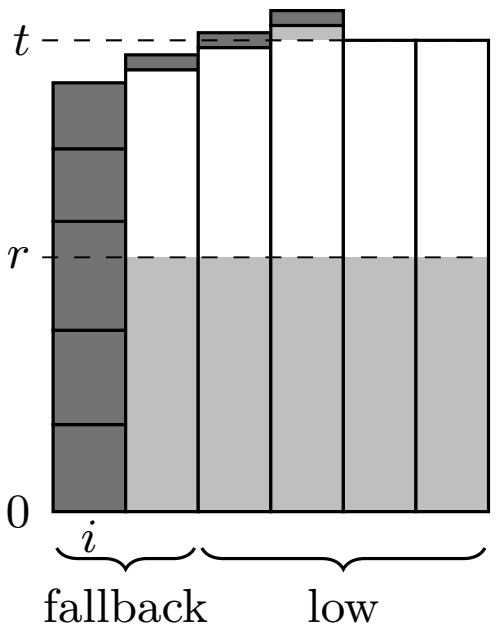
\begin{figure}[t]
  \centering
\begin{tikzpicture}[x=1cm,y=1cm,scale=0.6,font=\small,
  every node/.style={inner sep=1.5pt},
  job/.style={draw=black,semithick},
  selected/.style={fill=black!55},
  base/.style={fill=lightgray}]
  \def\bw{0.8}
  \def\loadscale{8}
  \def\tlevel{0.64951}
  \def\rlevel{0.35049}
  \def\openingsecond{0.60901}
  \def\secondload{0.62950}
  \def\openingthird{0.63951}
  \def\thirdload{0.66000}
  \def\openingfourth{0.67000}
  \def\topload{0.69049}
  \pgfmathsetmacro{\yt}{\loadscale*(\tlevel)}
  \pgfmathsetmacro{\yr}{\loadscale*(\rlevel)}

  \def\block#1#2#3#4{%
    \path[#4] (#1,{\loadscale*(#2)})
      rectangle ({#1+\bw},{\loadscale*(#3)});
  }
  \def\opening#1#2{%
    \block{#1}{0}{#2}{fill=white}
    \block{#1}{0}{\rlevel}{base}
    \pgfmathtruncatemacro{\hasexcess}{#2>\tlevel}%
    \ifnum\hasexcess=1
      \block{#1}{\tlevel}{#2}{base}
    \fi
    \block{#1}{0}{#2}{job}
  }
  \def\selectedjob#1#2#3{%
    \block{#1}{#2}{#3}{selected}
    \block{#1}{#2}{#3}{job}
  }

  \foreach \bottom/\top in {0/0.12,0.12/0.25,0.25/0.40,0.40/0.50,0.50/0.59101}{
    \selectedjob{0}{\bottom}{\top}
  }
  \opening{0.8}{\openingsecond}
  \selectedjob{0.8}{\openingsecond}{\secondload}
  \opening{1.6}{\openingthird}
  \selectedjob{1.6}{\openingthird}{\thirdload}
  \opening{2.4}{\openingfourth}
  \selectedjob{2.4}{\openingfourth}{\topload}
  \opening{3.2}{\tlevel}
  \opening{4.0}{\tlevel}

  \draw[black,dashed,line width=.4pt] (-0.12,\yt)--(4.8,\yt);
  \node[anchor=east] at (-0.15,\yt) {$t$};
  \draw[black,dashed,line width=.35pt] (-0.12,\yr)--(4.8,\yr);
  \node[anchor=east] at (-0.15,\yr) {$r$};
  \draw[line width=.4pt] (0,0)--(4.8,0);
  \node[anchor=east] at (-0.15,0) {$0$};
  \node[anchor=north] at (0.4,0) {$i$};

  \foreach \startx/\endx/\classlabel in {
    0/1.6/fallback,1.6/4.8/low}{
    \draw[decorate,
      decoration={brace,mirror,amplitude=4pt},semithick]
      (\startx+0.04,-0.40) -- (\endx-0.04,-0.40)
      node[midway,below=6pt,align=center]
        {\classlabel};
  }
\end{tikzpicture}
  \caption{Illustration of the structure and weight contributions of nonfallback jobs on low and fallback machines.
Jobs on machine $i$ and jobs of size below $r$ on the other machines are shaded dark and occupy pairwise disjoint vertical intervals.
Light-gray regions represent the weight of the remaining opening jobs.
The job portions above $t$ sum to $E_\ell$.}
  \label{fig:disjoint_vertical}
\end{figure}

We now count the weight contributions towards $W_t$.
The jobs in the disjoint intervals have weight at most their size, and their portions below $t$ total at most $t$.
Each remaining opening job has weight $r+(p-t)_+$, namely $r$ plus its portion above $t$.
All job portions above $t$ total $E_\ell$.
Hence $W_t\le r(\ell+f-1)+t+E_\ell$.

Every fallback job has weight at most $w_t(1) = 2r$.
Covered machines have weight at most $6/5$ each, and each high machine has weight at most its load.
Applying Lemma~\ref{lem:dual_bound_opt} with $\tau=t$ and substituting the bound on $W_t$ gives
\[\OPT \le (2t-1)m+r(\ell+f-1)+t+E_\ell+2rf+\frac65c+\frac45h+E_h.\]
Substituting $m=\ell+h+c+f$, $r=1-t$, and the value decomposition from Equation~\eqref{eq:value_decomposition} yields the claimed bound.
\end{proof}

Adding three times Equation~\eqref{eq:ebf-first-opt} to the bound in
Claim~\ref{claim:second_opt_bound} and dividing by four gives
\begin{align*}
\OPT
&\le \ALG+\left(\frac t2+\frac1{10}\right)(c+f)
          +\left(\frac t2-\frac1{10}\right)(h+1)\\
&=\frac32\ALG-\frac15m+\frac1{10}
  -\frac12\left(t-\frac25\right)(\ell-c-f-1) -\frac12E_\ell
  -\frac12\left(E_h-\left(t-\frac35\right)h\right),
\end{align*}
where the equality uses the value decomposition from Equation~\eqref{eq:value_decomposition}.
All three quantities subtracted on the right are nonnegative:
the first because $t>3/5$ and $\ell\ge c+f+1$,
the second by definition, and the third by
Claim~\ref{claim:high_excess}.
Discarding them yields
$\OPT\le\frac32\ALG-\frac15m+\frac1{10}$.
Using $\OPT\le m$, we conclude that
$\ALG \ge \left(\frac45-\frac1{15m}\right)\OPT$.
\end{proof}

The matching upper bound uses pairs of jobs whose combined size just exceeds the EBF threshold.
\begin{example}
Let $m$ be even and $0<\delta<2/5$.
Give $m$ jobs of size $3/5+\delta$, followed by $m/2$
jobs of size $1$.
The first $m$ jobs occupy distinct machines.
Each unit job then triggers fallback and is assigned to a distinct machine of load $3/5+\delta$.
Therefore,
\[\ALG =\frac m2+\frac m2\left(\frac35+\delta\right) =\left(\frac45+\frac\delta2\right)m.\]
The optimum pairs the first $m$ jobs on $m/2$ machines and assigns the unit jobs to the rest.
Thus $\OPT=m$, giving a ratio of $\frac45+\frac\delta2$,
arbitrarily close to $4/5$. For odd $m$, prepend a unit job to the example on $m-1$ machines.
No later job fits on its machine within the threshold, and each
fallback goes to a machine of load $3/5+\delta<1$.
This adds one to both $\ALG$ and $\OPT$. Letting $\delta$ tend to
zero, the competitive ratio on $m$ machines is at most
$4/5+1/(5m)$.\qed
\end{example}
Together with Theorem~\ref{thm:EBF}, this gives an asymptotic competitive ratio of exactly $4/5$.
Moreover, the finite-$m$ correction of $\frac{1}{15m}$ is also tight whenever $m\equiv3\pmod4$.
\begin{example} \label{ex:ebf_correction}
Let $m=4r-1$ for an integer $r\ge1$, and set $\varepsilon=1/(15r)$ and $p=3/5+\varepsilon$.
Give, in order, $(3r-1)(6r-1)$ jobs of size $\varepsilon$, then $3r-1$ jobs of size $p$, and finally $r$ unit jobs.
The jobs of size $\varepsilon$ fill $r-1$ machines to load $6/5$ and leave one machine at load $p$.
Since $2p>6/5$, each subsequent job of size $p$ opens a new machine, leaving $3r$ machines at load $p$.
Each unit job then triggers fallback on a distinct machine of load $p$.
Thus $\ALG=(r-1)+r+2rp=\frac45m-\frac1{15}$.

An optimal assignment puts each unit job on its own machine and combines each job of size $p$ with $6r-1$ jobs of size $\varepsilon$.
Since $p+(6r-1)\varepsilon=1$, all $m$ machines have load $1$.
Therefore $\OPT=m$, giving a ratio of $\frac45-\frac1{15m}$.\qed
\end{example}

Among fixed thresholds for EBF, $\rho=6/5$ gives the optimal asymptotic competitive ratio guarantee.
\begin{proposition}\label{prop:ebf_optimal_threshold}
For every fixed threshold $\rho>0$ other than $6/5$, $\EBF_m(\rho)$ does not achieve an asymptotic competitive guarantee of $4/5$.
\end{proposition}

\begin{proof}
For $0<\rho\le1$, $\EBF_m(\rho)$ never exceeds the deadline while a machine is idle.
The construction in Proposition~\ref{prop:extension} therefore gives an upper bound of $3/4$ for every even $m$.
Henceforth assume $\rho>1$.
We consider three ranges of thresholds.

\emph{Case $1<\rho<6/5$.}
Choose $\rho/2<p<3/5$.
For any even $m$, give $m$ jobs of size $p$, followed by $m/2$
unit jobs.
Since $2p>\rho$, the first $m$ jobs occupy distinct machines.
Each unit job then triggers fallback on a distinct machine of
load $p$.
The optimum pairs the first $m$ jobs on half the machines and
assigns the unit jobs to the rest.
Thus $\OPT=m$ and
\[
\frac{\ALG}{\OPT}=\frac{1+p}{2}<\frac45.
\]

\emph{Case $6/5<\rho<4/3$.}
For a sufficiently large integer $r$, set
\[
p=\frac{\rho}{2}+\frac1r,
\qquad
\varepsilon=\frac{1-p}{r},
\qquad
k=\left\lfloor\frac{\rho}{\varepsilon}\right\rfloor,
\qquad
m=r+k.
\]
Give, in order, $rk$ jobs of size $\varepsilon$, then $k$ jobs
of size $p$, and finally $r$ unit jobs.

The first phase fills $r$ machines to load $k\varepsilon$,
leaving $k$ machines empty.
For sufficiently large $r$, we have
$1<k\varepsilon\le\rho$ and $k\varepsilon+p>\rho$.
Since also $2p>\rho$, each job of size $p$ opens a new machine.
Moreover, $p+1>\rho$ and $k\ge r$, so each unit job triggers
fallback on a distinct machine of load $p$.
Therefore, $\ALG=2r+(k-r)p$.
An optimal assignment puts each unit job on its own machine
and combines each job of size $p$ with $r$ jobs of size
$\varepsilon$.
Since $p+r\varepsilon=1$, every machine has load $1$,
giving $\OPT=m$.

As $r\to\infty$, we have $p\to\rho/2$ and
$k/r\to\rho/(1-\rho/2)$.
Consequently,
\[
\frac{\ALG}{\OPT}
=\frac{2r+(k-r)p}{r+k}
\longrightarrow
\frac{3\rho^2-6\rho+8}{2(\rho+2)}
=\frac45-\frac{(5\rho-6)(4-3\rho)}{10(\rho+2)}
<\frac45.
\]

\emph{Case $\rho\ge4/3$.}
For even $m$, give $m$ jobs of size $2/3$.
Since two such jobs fit within the threshold, EBF uses at most $m/2$ machines and thus earns at most $m/2$.
The optimum earns $2m/3$ by assigning one job to each machine, so $\ALG/\OPT\le 3/4$.
\end{proof}

Furthermore, to improve upon the $3/4$ competitive ratio of List Scheduling, an online algorithm must allow loads to exceed the deadline even when some machines are idle.
\begin{proposition} \label{prop:extension}
Any online algorithm that avoids exceeding the deadline while some machine is idle has a competitive ratio of at most $3/4$.
\end{proposition}

\begin{proof}
Consider an even number $m$ of machines, $0<\delta<1/2$, and a sequence of $m$ jobs of size $1/2+\delta$, followed by $m/2$ jobs of size $1$.
Any algorithm in this class must assign the first $m$ jobs to distinct machines.
Each unit job then adds at most $1/2-\delta$ to the early work, yielding a total value of at most $\left(\frac34+\frac{\delta}{2}\right)m$.
In contrast, the optimum pairs the first $m$ jobs and assigns the remaining jobs to the other $m/2$ machines, achieving value $m$.
Letting $\delta\downarrow 0$ gives a competitive ratio of at most $3/4$ for every even $m$.
\end{proof}

\subsection{An Asymptotically \texorpdfstring{$0.851$}{0.851}-Competitive Grouping Algorithm} \label{sec:grouping}

In this section, we describe an algorithm called \emph{Grouping} and show it is asymptotically $\rho$-competitive, where $\rho=(17+\sqrt{3})/22\approx 0.851$.

We use geometric rounding with parameter $\varepsilon=1/\sqrt{m}$.
A job with size $p \geq \varepsilon$ is rounded down to the nearest $\hat{p} = \varepsilon(1+\varepsilon)^i\leq p$ with $i\in\Z_{\ge0}$, and we say that this job belongs to the \emph{regular class} of size $\hat{p}$.
Every job of size $p<\varepsilon$ belongs to the \emph{tiny class}, and keeps its original size $\hat{p} = p$.
Since job sizes are at most $1$, the total number $K$ of classes satisfies $K\le 2+\log_{1+\varepsilon}(1/\varepsilon) = O(\sqrt{m}\log m)$.
Unless stated otherwise, we use rounded job sizes throughout this section.

Grouping runs in two \emph{phases}.
During the first phase, all jobs assigned to a given machine belong to the same class.
Initially, every machine is \emph{fresh}, with no jobs and no class.
When a fresh machine receives its first job, it becomes the \emph{open} machine for that class.
Grouping considers the open machine for each subsequent job of its class.
Once a machine is \emph{closed}, it receives no further jobs during the first phase.
Each class may have any number of closed machines but at most one open machine at a time.

The first phase proceeds as follows.
When a job of (rounded) size $p$ arrives, check whether its class has an open machine.
If so, let $L\leq 1$ be its current load, and let $V$ and $E$ be the total volume and early work, respectively, of the previously assigned jobs in this class.
Place the incoming job on the open machine if the following test passes
\begin{equation} \label{eq:acceptance}
    E+\min\{p,1-L\}\geq \rho\cdot(V+p),
\end{equation}
and close it if its new load $L + p$
exceeds~$1$.
If the test fails, close this machine, and request to open a fresh machine for this job.
If the class for the incoming job does not have an open machine, it also requests to open a fresh one.
The first time this request is unsuccessful, phase one ends and phase two starts.
In phase two, Grouping simply continues as \emph{List Scheduling} (LS): the current job and all subsequent jobs are assigned to a (currently) least-loaded machine.
Algorithm~\ref{alg:grouping} gives a more detailed implementation of Grouping.

\begin{algorithm}[!ht]
\caption{\textsc{Grouping} with target $\rho$} \label{alg:grouping}
\begin{algorithmic}[1]
\State $\varepsilon \gets 1/\sqrt{m}$, \quad $f \gets 1$, \quad
       $\mathit{phase} \gets 1$
\State $L_i \gets 0$ for each machine $i \in [m]$
\State $(V_c,E_c,o_c) \gets (0,0,\bot)$ for each class $c$
       \Comment{volume, early work, open machine}

\For{each arriving job $j$ of size $x$}
    \If{$x < \varepsilon$} \Comment{tiny class}
        \State $c \gets 0$, \quad $p \gets x$
    \Else \Comment{regular class}
        \State $c \gets 1+\lfloor\log_{1+\varepsilon}(x/\varepsilon)\rfloor$
        \State $p \gets \varepsilon(1+\varepsilon)^{c-1}$
    \EndIf

    \If{$\mathit{phase}=1$}
        \State $i \gets o_c$
        \If{$i\ne\bot$ \textbf{and} $E_c+\min\{p,1-L_i\}<\rho(V_c+p)$}
            \State $i \gets \bot$ \Comment{close machine}
        \EndIf
        \If{$i=\bot$ \textbf{and} $f\le m$} \Comment{request to open a fresh machine}
            \State $i \gets f$, \quad $f \gets f+1$
        \EndIf
        \If{$i=\bot$} \Comment{unsuccessful request}
            \State $\mathit{phase} \gets 2$
        \Else
            \State $V_c \gets V_c+p$, \quad $E_c \gets E_c+\min\{p,1-L_i\}$ \Comment{update volume and early work}
            \State $o_c \gets i$ if $L_i+p\le 1$, and $\bot$ otherwise \Comment{close machine if full}
        \EndIf
    \EndIf

    \If{$\mathit{phase}=2$}
        \State Choose $i \in \arg\min_{h\in[m]} L_h$ \Comment{least-loaded machine}
    \EndIf
    \State Assign $j$ to machine $i$ and set $L_i \gets L_i+p$
\EndFor
\end{algorithmic}
\end{algorithm}

\begin{theorem} \label{thm:17_20}
The asymptotic competitive ratio of Grouping is $\frac{17+\sqrt{3}}{22}$.
\end{theorem}

While in the first phase the algorithm is $\rho$-competitive by construction (even per class), the main difficulty of the proof is to show that the algorithm remains competitive within the second phase. To understand the second phase, however, we need to analyze the state at the end of the first phase.

Fix a regular size $p$ and let $k=\lfloor1/p\rfloor$.
The first $k$ jobs on a machine always fit.
The only decision is whether to take a $(k+1)$-st job, in which case the machine earns one unit of early work on a total volume of $(k+1)p$.
If $\rho(k+1)p\le1$, even a machine that takes this job earns the required fraction of its volume, so every closed machine takes it.
Otherwise, the algorithm keeps the extra job whenever doing so preserves the target for the class.

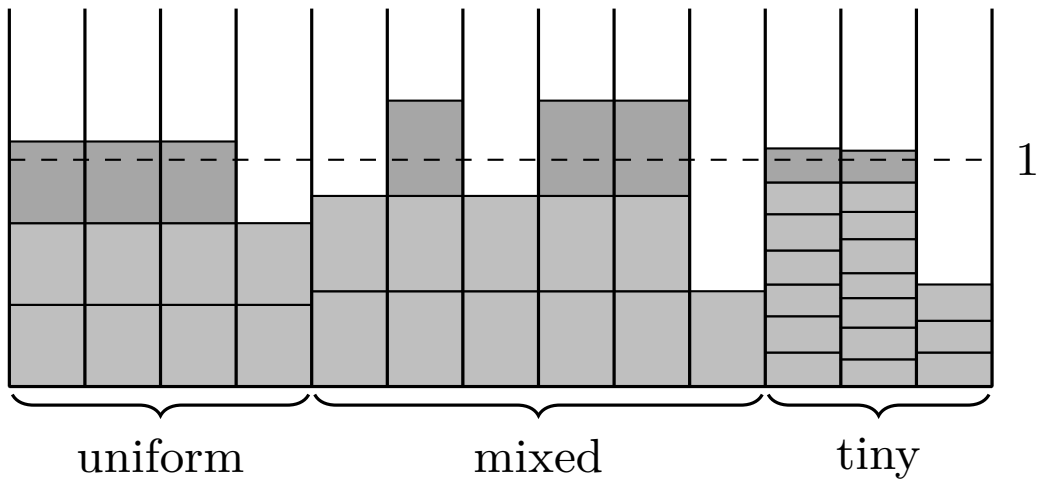
\begin{figure}[ht]
    \centering
\begin{tikzpicture}[x=1cm,y=3cm,scale=0.5,font=\small,
  every node/.style={inner sep=2pt}]
  \pgfmathsetmacro{\uniformsize}{(7/6)^5/6}
  \pgfmathsetmacro{\mixedsize}{(7/6)^6/6}

  \def\drawjob#1#2#3{%
    \pgfmathsetmacro{\jobtop}{#3}%
    \ifdim\jobtop pt>1pt \def\jobshade{gray!70}%
    \else                \def\jobshade{lightgray}\fi
    \draw[fill=\jobshade,draw=black,thin]
      (#1,{#2}) rectangle ({#1+1},\jobtop);
  }

  \foreach \x/\countjobs in {0/3,1/3,2/3,3/2}{
    \foreach \j in {1,...,\countjobs}{
      \drawjob{\x}{(\j-1)*\uniformsize}{\j*\uniformsize}
    }
  }

  \foreach \x/\countjobs in {4/2,5/3,6/2,7/3,8/3,9/1}{
    \foreach \j in {1,...,\countjobs}{
      \drawjob{\x}{(\j-1)*\mixedsize}{\j*\mixedsize}
    }
  }

  \def\tinymachine#1#2{%
    \foreach \hi [remember=\hi as \lo (initially 0)] in {#2}{
      \drawjob{#1}{\lo}{\hi}
    }}
  \tinymachine{10}{0.15,0.31,0.45,0.60,0.76,0.90,1.05}
  \tinymachine{11}{0.12,0.26,0.39,0.50,0.65,0.77,0.90,1.04}
  \tinymachine{12}{0.15,0.29,0.45}

  \draw[black,semithick] (0,0) -- (13,0);
  \foreach \x in {0,...,13}
    \draw[black,semithick] (\x,0) -- (\x,{5/3});
  \draw[black,dashed,thin] (0,1) -- (13,1);
  \node[right] at (13.15,1) {$1$};

  \foreach \a/\b/\name in {0/4/uniform,4/10/mixed,10/13/tiny}
    \draw[decorate,decoration={brace,mirror,amplitude=4pt},semithick]
      ({\a+0.04},-0.035) -- ({\b-0.04},-0.035)
      node[midway,below=6pt] {\name};
\end{tikzpicture}
    \caption{A uniform class, a mixed class, and the tiny class during
    phase one of Grouping. Within each class, machines appear in the
    order in which they were opened. The rightmost machine is open.
    Dark shading marks the job that takes a machine's load above~$1$.}
    \label{fig:grouping-classes}
\end{figure}

We call a regular class of size $p$ \emph{uniform} if $\rho(k+1)p\le1$ and \emph{mixed} otherwise.
Figure~\ref{fig:grouping-classes} illustrates how Grouping assigns jobs within each class during phase one.
For mixed classes, the following lemma gives the exact number of machines the class uses for a given number of jobs and a lower bound, uniform across regular classes, on how many of its closed machines took the extra job.

\begin{lemma} \label{lem:counts}
Consider a mixed class of size $p$.
Let $N$ be the number of jobs of this class assigned during phase one.
These jobs occupy exactly $\lceil N d(p)\rceil$ machines, where
\begin{equation}\label{eq:d}
 d(p) = \frac1k \left(1 - \frac{(1-\rho)p}{(k+1)p-1}\right) \in \left(\frac{1}{k+1},\frac{1}{k}\right).
\end{equation}
Let $M$ be the number of these machines that are closed during phase one.
At least $\lfloor M(1-\rho)/\rho\rfloor$ of them contain $k+1$ jobs.
\end{lemma}

\begin{proof}
A machine with $k$ jobs earns $(1-\rho)kp$ more than its target,
while a machine with $k+1$ jobs falls short by $\rho(k+1)p-1$.
Let $x$ be the fraction of $k$-job machines at which the two balance, so
\[x(1-\rho)kp=(1-x)\bigl(\rho(k+1)p-1\bigr), \qquad \text{so} \qquad x = \frac{\rho(k+1)p-1}{(k+\rho)p-1} \in (0,1),\]
where we used $(k+\rho)p-1 > \rho (k+1)p - 1 > 0$ to argue that $0 < x < 1$.

We first show that exactly $\lceil M x\rceil$ of the $M$ closed machines contain $k$ jobs.
Indeed, if $M = 0$, then no machine closes, in particular none with $k$ jobs.
Suppose that when $M-1$ machines have closed, $\lceil (M-1) x\rceil$ did so with $k$ jobs.
The $M$-th machine takes the extra job if
\begin{equation} \label{eq:test_ratio}
\frac{kp \lceil (M-1) x\rceil + (M- \lceil (M-1) x\rceil)}{kp \lceil (M-1) x\rceil+(M- \lceil (M-1) x\rceil)(k+1)p }\ge\rho \quad\iff \quad \lceil (M-1) x\rceil \ge Mx.
\end{equation}
Since $\lceil Mx\rceil-1 \leq \lceil (M-1) x\rceil \leq \lceil Mx\rceil$, exactly one of these two inequalities must hold with equality.
If it is the former, Equation~\eqref{eq:test_ratio} fails, and the current machine closes with $k$ jobs and the count increases to $\lceil Mx\rceil$.
If it is the latter, Equation~\eqref{eq:test_ratio} holds, and the current machine takes the extra job, so the count stays at $\lceil Mx\rceil$.

In phase one, $T$ machines (counting both closed and open) can take up to $(k+1)T-\lceil Tx\rceil=\lfloor T(k+1-x)\rfloor$ jobs.
Hence, $T$ machines can contain $N$ jobs if
\[\lfloor T(k+1-x)\rfloor \geq N \iff T(k+1-x) \geq N \iff T \geq N/(k+1-x).\]
Conversely, $N$ jobs occupy the least number of machines that can contain $N$ jobs, namely $T = \lceil N/(k+1-x)\rceil$.
This proves the first claim since $1/(k+1-x)=d(p)$.
We also have that $d(p) \in (1/(k+1),1/k)$ since $0<x<1$.

Among the $M$ machines closed during phase one, exactly $M-\lceil Mx\rceil=\lfloor M(1-x)\rfloor$ contain $k+1$ jobs, giving the stated lower bound.
Since $kp\le1$, we have $(k+\rho)p-1\le\rho p$, and so
\[1 - x = \frac{(1-\rho)kp}{(k+\rho)p-1} \geq \frac{(1-\rho)k}{\rho} \geq \frac{1-\rho}{\rho}.\]
This proves the second claim.
\end{proof}

To handle the interesting case in which a switch to phase two occurs and yet $\ALG<\rho m$, we again use the dual of the configuration LP.
Recall that a machine price $\alpha$ and job prices $\beta(p)$ are dual feasible if the price of a machine and its jobs together covers the early work of every configuration.
We aim to find prices such that
\begin{equation}\label{eq:comparison}
\rho\left(m\alpha + \sum_j \beta(p_j)\right) \leq \ALG + O(K).
\end{equation}
In phase two, even a large job may contribute little early work if only a small part of it fits before the deadline.
Meanwhile, a job of size $p$ increases the dual solution by $\beta(p)$ regardless of the phase it is presented.
This motivates looking for job prices $\beta(p)$ as low as possible, which forces us to compensate with a high machine price $\alpha$ to ensure feasibility.
We aim to cover this high price $\alpha$ by jobs assigned during phase one of the algorithm.

Let us motivate the conditions we require these dual prices to satisfy in order to get the bound from Equation~\eqref{eq:comparison} by sketching its proof.
We decompose the contributions to the value of both the dual solution and the algorithm's solution by phase, and within phase one we decompose it by class of jobs.
During phase one, a mixed class of size $p$ contributes at least $\rho p$ early work per job on average, so it suffices to ensure that each job's contribution to the dual value in Equation~\eqref{eq:comparison} is at most $p$.
On average, a job uses a fraction $d(p)$ of a machine; hence, in addition to its job price $\beta(p)$, we may attribute to it the same fraction of the machine price $\alpha$.
We thus seek prices satisfying $\alpha d(p) + \beta(p) \le p$ for each mixed class.

In a uniform class with size $p$, every closed machine contributes one unit of early work on volume at most $1/\rho$.
For any machine price $\alpha$, the number of jobs of size $p$ in volume $1/\rho$ is at most $1/(\rho p)$, so it suffices that the dual contribution satisfies $\alpha + \beta(p)/(\rho p) \leq 1/\rho$, which is equivalent to $\beta(p)\le(1-\alpha\rho)p$.
The same condition suffices for jobs of size $p$ in the tiny class.

At the switch all machine prices have been accounted for, so it suffices for each phase-two job of size $p$ to earn at least $\rho\beta(p)$ in early work.
We show that, for large enough $m$, the least-loaded machine has at least $\rho/5$ units of space remaining before the deadline.
Thus a price satisfying $\beta(p) \leq 1/5$ suffices for every job that crosses the deadline.
\begin{lemma}\label{lem:prices}
There exist a machine price $\alpha$ and job prices $\beta(p)$ that are dual feasible and satisfy $\alpha d(p) + \beta(p)\le p$ for every mixed class of size $p$.
Moreover, for every $p\in[0,1]$, $\beta(p)\le \min\{(1-\alpha\rho)p,\,1/5\}$.
\end{lemma}
With such prices $\alpha$ and $\beta(p)$, we can now show the main theorem.
\begin{proof}[Proof of Theorem~\ref{thm:17_20}]
Work with rounded sizes.
If phase one never fails, the class rule gives $\ALG\ge\rho\sum_j p_j\ge\rho\OPT$.
If $\ALG\ge\rho m$, then $\ALG\ge\rho\OPT$ since $\OPT\le m$.
Assume that a switch occurs and $\ALG<\rho m$.

At the switch all $m$ machines are occupied, so we sum the prices of the machines and their jobs class by class.
Consider a mixed class of size $p$ with $N$ jobs assigned in phase one.
By Lemmas~\ref{lem:counts} and~\ref{lem:prices}, the total price of its
machines and jobs is
\[\alpha\lceil Nd(p)\rceil + N\beta(p) \le N\bigl(\alpha d(p)+\beta(p)\bigr)+\alpha \le Np+1,\]
where we used $\alpha\le1$.
In phase one, by the acceptance rule, the class has earned at least $\rho Np$ units of early work.
Thus $\rho$ times its total price is at most its early work plus $\rho$.

In a uniform class, a closed machine takes the crossing job and has load $(k+1)p\in[1,1/\rho]$.
In the tiny class, all closed machines have load at least $1$ since taking the crossing gives volume at most
$1+\varepsilon \leq 1/\rho$ for $m$ large enough.
By Lemma~\ref{lem:prices}, the total price of any machine in these classes and its jobs is at most $\alpha+(1-\alpha\rho)/\rho=1/\rho$.
Thus $\rho$ times the total price of the machines and jobs in such a class is at most the number of machines it occupies.
Since each closed machine earns one unit of early work and at most one machine is open, this number is at most the early work of the class plus one.

Summing over the $K$ classes, the early work at the switch is at least
\[\rho\left(m\alpha+ \sum_{j\text{ in phase one}}\beta(p_j)\right)-K. \]

At the switch, at least $m/6-K$ machines have reached the deadline.
Indeed, every closed machine in a uniform class or the tiny class has done so and in a mixed class Lemma~\ref{lem:counts} gives a fraction at least $(1-\rho)/\rho>1/6$, up to one machine.

At every subsequent arrival, more than $(1-\rho)m$ units of space remain unused, all on at most $5m/6+K$ machines.
Since $K=o(m)$ and $\rho<6/7$, a least-loaded machine has at least $6(1-\rho)/5-o(1)>\rho/5$ remaining units of space for sufficiently large $m$.
Consider an arriving job of size $p$ from any class.
If it fits on this machine, it contributes its size $p \geq \beta(p) \ge \rho\beta(p)$ as early work.
If it crosses, it contributes at least $\rho/5 \ge \rho\beta(p)$ as early work, since $\beta(p) \le 1/5$ by Lemma~\ref{lem:prices}.
In either case, the extra early work is at least the extra price $\rho\beta(p)$.

Summing the two phases gives $\ALG\ge\rho\OPT-K$ for the rounded instance.
Every closed machine at the switch has earned at least $1/2$,
so $\OPT\ge(m-K)/2$.
Restoring the original sizes can only increase the early work of our assignment and increases $\OPT$ by at most a factor of $1+\varepsilon$.
Thus the ratio on the original instance is at least $\rho-O(K/m+\varepsilon)=\rho-O(\log m/\sqrt m)$. Together with Proposition~\ref{prop:upper}, this shows that the asymptotic competitive ratio of Grouping is $\rho$.
\end{proof}

\begin{proof}[Proof of Lemma~\ref{lem:prices}]
Set $\alpha=4/5$. We choose $\beta(p)+\beta(1-p)=1-\alpha$, so
a machine and two complementary jobs have total price one.
For $0\le p<1/2$ such that $1-p$ is a mixed size, we have
$\lfloor 1/(1-p)\rfloor=1$. By Lemma~\ref{lem:counts}, the bound
$\alpha d(1-p)+\beta(1-p)\le1-p$ is then equivalent to
\[
    \beta(p)\ge p-\alpha\frac{(1-\rho)(1-p)}{1-2p}.
\]
The curve on the right is concave. Its tangent through $(0,0)$
touches it at $1-1/\sqrt2$, and its tangent through $(1/2,1/10)$
touches it at $3/2-1/\rho$. On $[0,1/2]$, let $\beta$ agree with
the curve between these two points of tangency and with the
corresponding tangent on either side. For $p>1/2$, set
$\beta(p)=1/5-\beta(1-p)$.

On $[0,1/2]$, $\beta$ is concave and lies above the curve, giving
the required density bound for every mixed size larger than $1/2$.
The slopes of the left and right tangents are, respectively,
\[
    1-\alpha(3+2\sqrt2)(1-\rho)
    \qquad\text{and}\qquad
    1-\frac{\alpha\rho^2}{4(1-\rho)}.
\]
Since $\rho<6/7<(3+2\sqrt2)(1-\rho)$ and $\rho^2<5(1-\rho)$,
all slopes of $\beta$, including after reflection, lie between
zero and $1-6\alpha/7$. In particular, $\beta$ is nondecreasing
from $\beta(0)=0$ to $\beta(1)=1/5$, and
$\beta(p)\le(1-6\alpha/7)p\le(1-\alpha\rho)p$.

We verify dual feasibility first for a configuration of total size one.
Concavity on $[0,1/2]$ and the values $\beta(0)=0$ and
$\beta(1/2)=1/10$ give $\beta(p)\ge p/5$ on this interval.
Thus, if every job has size at most $1/2$, their total price is
at least $1/5$. Otherwise, let $1-x$ be the size of the unique
job larger than $1/2$. The remaining jobs have total size $x$.
By concavity and $\beta(0)=0$, their total price is at least
$\beta(x)$, so all jobs together have price at least
$\beta(x)+\beta(1-x)=1/5$. In both cases the machine and its jobs
have total price at least one. If the total size exceeds one,
reduce job sizes until they sum to one and use monotonicity of
$\beta$. If the total size is less than one, add a job of the
missing size and use $\beta(p)\le p$.

It remains to verify the density bound for mixed sizes $p\le1/2$.
We use the expression in Equation~\eqref{eq:d} on each interval with fixed
$k=\lfloor1/p\rfloor$. For $k=3$, take $q=(5+\sqrt3)/22$.
Substituting the values of $\rho$ and $q$ gives
\[
    \frac{(1-\rho)(1-p)}{1-2p}-d(p)
    =\frac{(14\rho-6)(p-q)^2}{3(1-2p)(4p-1)}.
\]
Thus $p-\alpha d(p)$ and the curve defining $\beta$ have the
same value and derivative at $q$. Since
$1-1/\sqrt2<q<3/2-1/\rho$, this is also a point of tangency
with $\beta$. Their common tangent lies above $\beta$ by
concavity and below $p-\alpha d(p)$ by convexity of the latter
on the interval with $k=3$. Hence $\alpha d(p)+\beta(p)\le p$.

A mixed size satisfies $k<\rho/(1-\rho)=4+\sqrt3$, since
$p\le1/k$ and $\rho(k+1)p>1$. This leaves $k=2,4,5$.
Writing $x=k+1-1/p>0$ in Equation~\eqref{eq:d} and applying the
arithmetic-geometric mean inequality gives
\[
    k\frac{d(p)}p
    =k+2-\rho-x-\frac{(k+1)(1-\rho)}x
    \le \bigl(\sqrt{k+1}-\sqrt{1-\rho}\bigr)^2.
\]
Since $1-\rho>4/27$, this gives
\[
    \frac{d(p)}p
    \le \frac{(\sqrt{k+1}-2/\sqrt{27})^2}{k}
    <\begin{cases}
        11/12,& k=2,\\
        6/7,& k=4,5.
    \end{cases}
\]
For $k=2$, mixedness gives $p>1/(3\rho)>3/8$, so
$p-\alpha d(p)\ge(1-11\alpha/12)p>1/10\ge\beta(p)$.
For $k=4,5$, the claim follows from
$\beta(p)\le(1-6\alpha/7)p$.
\end{proof}

The asymptotic competitive ratio of Grouping is at most $\rho$, even if we allow for a different target ratio between early work and volume.
\begin{proposition}\label{prop:upper}
For every target $r\in[0,1]$, the asymptotic competitive ratio of Grouping is at most $\rho$.
\end{proposition}
\begin{proof}
Fix a target $r\in[0,1]$ and use it in place of $\rho$ in the definition of a mixed class and in Lemma~\ref{lem:counts}.
All conclusions of the lemma still hold, except that at $r=1$ every crossing is rejected and
hence $d(p)=1/k$.

First suppose $r\le\rho$. Give $m$ unit jobs and let $p$ be
their rounded size, which exceeds $1/2$ for sufficiently large $m$.
All jobs are assigned in phase one, and $\OPT=m$. If $2rp\le1$,
the jobs occupy $\lceil m/2\rceil$ machines. Otherwise the class
is mixed, and
\[
    d(p)=1-\frac{(1-r)p}{2p-1}\le r.
\]
Since each occupied machine earns one unit of early work at the
original sizes, the ratio is at most $\max\{1/2,r\}+1/m$.

Now suppose $r>\rho$. Give pairs of jobs of original sizes
$q=(5+\sqrt3)/22$ and $1-q$, stopping just before the first
pair that would cause a switch to phase two.
Let $N$ be the number of pairs given.
Figure~\ref{fig:grouping-upper} illustrates Grouping's schedule and an optimal schedule for such an instance.
At most one machine is still fresh,
since two fresh machines would suffice for another pair.
At most two machines are open, one for each size.

\begin{figure}[ht]
    \centering
\begin{tikzpicture}[x=1cm,y=3cm,scale=0.5,font=\small,
  every node/.style={inner sep=2pt},
  job label/.style={font=\tiny,xscale=0.82}]
  \pgfmathsetmacro{\smallsize}{(5+sqrt(3))/22}
  \pgfmathsetmacro{\largesize}{1-\smallsize}

  \def\drawjob#1#2#3#4{%
    \draw[draw=black,thin,fill=#4]
      (#1,{#2}) rectangle ({#1+1},{#3});}
  \def\machinegroup{%
    \foreach \x in {0,...,11}
      \draw[semithick] (\x,0) -- (\x,{5/3});
    \draw[semithick] (0,0) -- (11,0);
    \draw[black,dashed,thin] (0,1) -- (11,1);
    \node[right] at (11.15,1) {$1$};}

  \foreach \x/\countjobs in {0/3,1/4,2/4}{
    \foreach \j in {1,...,\countjobs}{
      \ifnum\j=4 \def\shadejob{gray!70}\else\def\shadejob{lightgray}\fi
      \drawjob{\x}{(\j-1)*\smallsize}{\j*\smallsize}{\shadejob}
    }}
  \foreach \x/\countjobs in {3/1,4/1,5/2,6/1,7/2,8/1,9/1,10/2}{
    \drawjob{\x}{0}{\largesize}{lightgray}
    \ifnum\countjobs=2
      \drawjob{\x}{\largesize}{2*\largesize}{gray!70}
    \fi}
  \machinegroup

  \begin{scope}[shift={(13,0)}]
    \foreach \x in {0,...,10}{
      \drawjob{\x}{0}{\largesize}{lightgray}
      \drawjob{\x}{\largesize}{1}{lightgray}
    }
    \machinegroup
  \end{scope}
\end{tikzpicture}
    \caption{Grouping's schedule (left) and an optimal schedule (right) on the upper bound instance for $m = N = 11$.}
    \label{fig:grouping-upper}
\end{figure}
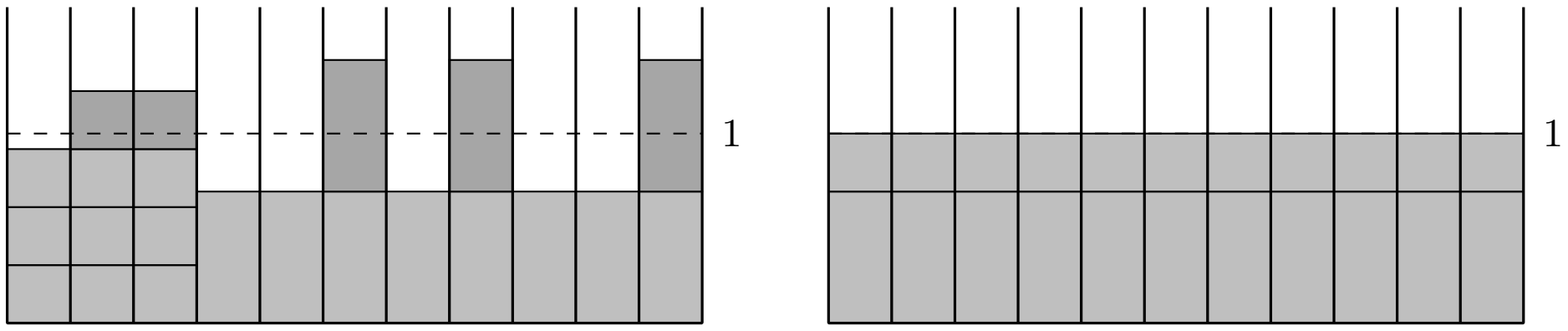

For sufficiently large $m$, the rounded sizes $s$ and
$\ell$ are both mixed, with $k=3$ and $k=1$,
respectively, since $4\rho q>1$ and $2\rho(1-q)>1$.
By the machine count and the fact that at least $m-1$ machines
are occupied,
\[
    m=N\bigl(d(s)+d(\ell)\bigr)+O(1).
\]
As $m$ grows, the rounded sizes tend to $q$ and $1-q$.
By Lemma~\ref{lem:counts}, the limiting sum of their densities is affine
in $r$. At $r=\rho$ it is one by the equality at $q$ in the
proof of Lemma~\ref{lem:prices}, and at $r=1$ it is $1/3+1$.
Thus
\[
    \frac mN\longrightarrow 1+\frac{r-\rho}{3(1-\rho)}>1.
\]
In particular, $N<m$ for sufficiently large $m$.

For either rounded size $p$, the $N$ jobs occupy
$\lceil Nd(p)\rceil$ machines, so at least $N-k\lceil Nd(p)\rceil$
of them contain $k+1$ jobs. Each such machine loses $(k+1)p-1$
units of work. By Lemma~\ref{lem:counts}, the rounded early work of the
class is therefore at most
\[
    Np-\bigl(N-k\lceil Nd(p)\rceil\bigr)\bigl((k+1)p-1\bigr)
    \le rNp+k\bigl((k+1)p-1\bigr)\le rNp+1.
\]
The rounded volume of the pairs is at most $N$, and restoring
their original sizes adds at most $O(\varepsilon N)$ to their
early work. Thus Grouping has earned at most $rN+O(\varepsilon N+1)$.

Finally, give $m-N$ unit jobs.
Offline assigns each complementary pair to one machine and each unit job to its own machine, earning $\OPT=m$.
Each machine already closed before the unit jobs arrive
has original load at least $1-q$, since it holds at least one
large job or three small jobs, and $3q>1-q$. A unit job assigned
to any such machine gains at most $q$. The machines that were fresh or open
can gain at most three units of early work in total. Hence
\[
    \frac{\ALG}{\OPT}
    \le q+(r-q)\frac Nm+O(\varepsilon+1/m).
\]
The right-hand side tends to
\[
    q+\frac{r-q}{1+(r-\rho)/(3(1-\rho))}<\rho,
\]
where the strict inequality follows from $r>\rho$ and
$3(1-\rho)<\rho-q=6/11$. Together with the unit-job instance for
$r\le\rho$, this proves the proposition.
\end{proof}

\section{Tight Analysis of the Longest Processing Time First Rule} \label{sec:lpt}

The \emph{Longest Processing Time First} rule (LPT) \citep{Graham1969} considers jobs in nonincreasing order of size and assigns each to a least-loaded machine.
In this section we prove that LPT achieves an approximation ratio of $11/12 \approx 0.9167$ for the early work problem, and this is tight.

\begin{theorem} \label{thm:lpt}
LPT is an $11/12$-approximation for the early work problem.
\end{theorem}

We call an algorithm \emph{monotone} if increasing job processing times cannot decrease any coordinate of its load vector when sorted in nondecreasing order.
\begin{lemma} \label{lem:lpt_monotone}
LPT is a monotone algorithm.
\end{lemma}
\begin{proof}
Let $p\le q$.
Since sorting both vectors in nonincreasing order preserves coordinatewise dominance, we may assume that $p$ and $q$ are sorted in nonincreasing order.
We compare the two runs of LPT after each assignment, keeping their load vectors in nondecreasing order.
Initially, both vectors are zero.
Suppose that before assigning the $j$th job, the load vectors $\ell$ and $\ell'$ satisfy $\ell\le\ell'$.
Since LPT assigns each job to a least-loaded machine and $p_j\le q_j$, we have $(\ell_1+p_j,\ell_2,\ldots,\ell_m) \le (\ell'_1+q_j,\ell'_2,\ldots,\ell'_m)$.
Sorting these vectors preserves the inequality.
By induction, the same holds after all jobs have been assigned, proving monotonicity.
\end{proof}

We say that a machine \emph{overflows} if its load exceeds the deadline.
For any instance, fix an optimal schedule and shorten each job to the amount of its work completed by time $1$.
The optimal value remains unchanged and equals the total processing time $P\le m$ of the new instance.
By the previous lemma, the value of the LPT schedule cannot increase.
It therefore suffices to show that LPT achieves at least $\frac{11}{12}P$ whenever all jobs can be scheduled with no overflow.

\begin{proof}[Proof of Theorem~\ref{thm:lpt}]
Consider an instance with job sizes $p_1, \ldots, p_n$ that can be scheduled with no overflow.
We first show that LPT places every job larger than $1/3$ without overflow.
Suppose a job $j$ of size $p_j>1/3$ causes the first overflow.
Since the full instance can be scheduled with no overflow, so can the prefix up to job $j$.
Immediately before assigning $j$,
every machine contains either one or two jobs, each of size at least $p_j > 1/3$.
Any job that is alone would cause an overflow when paired with $j$, the shortest job in the prefix, so it must also be alone in any schedule of the prefix with no overflow.
Let $k$ be the number of machines with two jobs.
In a schedule with no overflow, $m-k$ machines contain singletons, and the remaining $k$ machines share the $2k$ paired jobs and $j$.
By the pigeonhole principle, one of these machines must contain at least three jobs larger than $1/3$, causing an overflow and contradicting the assumption.

If no machine overflows in the LPT schedule, it is optimal.
Otherwise, by the preceding argument, the shortest job on a most-loaded machine has size at most $1/3$.
Since this machine was least loaded immediately before that assignment, the gap between the least and the most-loaded machine is at most $1/3$ in the final schedule.
Let $k$ be the number of overflowing machines and $A$ the total overflow.
The overflowing machines have average load $1+A/k$, so the most-loaded machine has load at least $1+A/k$, and every other machine has load at least $2/3+A/k$.
Adding the loads of the two groups gives
\[P\ge k+A+(m-k)\left(\frac23+\frac Ak\right) =\frac{2m+k}{3}+\frac{mA}{k}.\]
Solving for the fraction of load that overflows and using $P\le m$, we obtain
\[\frac AP \le \frac{k}{m}\left(1-\frac{2m+k}{3P}\right) \le \frac{k}{m}\left(1-\frac{2m+k}{3m}\right) =\frac{k(m-k)}{3m^2}\le\frac1{12}.\]
Thus $\ALG=P-A\ge \frac{11}{12}P = \frac{11}{12}\OPT$.
\end{proof}

LPT's $11/12$ guarantee is tight for every even $m$ and asymptotically tight for odd $m$.
\begin{example} \label{ex:lpt_ub_even}
On two machines, give two jobs of size $1/2$ and three of size $1/3$.
LPT assigns one job of each size to each machine, then the remaining
job to either machine.
The resulting loads are $5/6$ and $7/6$, so $\ALG=\frac56+1=\frac{11}{6}$.
The optimum assigns both jobs of size $1/2$ to one machine
and all three jobs of size $1/3$ to the other.
Thus $\OPT=2$, giving a ratio of $11/12$.
For every even $m$, taking $m/2$ copies of this instance gives $\ALG=11m/12$ and $\OPT=m$.
Since $\OPT\le \mathrm{LP}_{\mathrm{conf}}\le m$, the ratio to the configuration LP value is also $11/12$.\qed
\end{example}

\begin{example} \label{ex:lpt_ub_odd}
Let $m=2r+1$ be odd.
Give one job of size $5/6$, $2r$ jobs of size $1/2$, and $3r$ jobs of size $1/3$.
LPT brings every machine's load to $5/6$, then assigns the remaining $r$ jobs to distinct machines.
This gives $r$ loads of $7/6$ and $r+1$ loads of $5/6$, so $\ALG=(11r+5)/6$.
The optimum leaves the job of size $5/6$ alone, pairs the
jobs of size $1/2$, and groups those of size $1/3$ into triples.
Thus $\OPT=2r+5/6$, giving
\[\frac{\ALG}{\OPT} =\frac{11r+5}{12r+5} =\frac{11}{12}+\frac{5}{12(6m-1)}.\tag*{\qed}\]
\end{example}

The same $11/12$ guarantee holds even against the configuration LP.
Indeed, we can replicate the instance so that a rational optimal LP solution scales to an integral schedule.
Since LPT repeats its original load profile, its value scales by the same factor.
This gives a lower bound of $11/12$ on the integrality gap, while a four-machine example gives an upper bound of $46/47$.
\begin{proposition}\label{prop:configuration_lp_gap}
For every early-work instance $I$, $\mathrm{LPT}(I) \ge \frac{11}{12}\mathrm{LP}_{\mathrm{conf}}(I)$.
The integrality gap of the configuration LP for the early work problem lies in $[11/12,46/47]$.
\end{proposition}
\begin{proof}
For the lower bound, fix an instance $I$ on $m$ machines.
The configuration LP has a bounded feasible region defined by integer coefficients and right-hand sides, so it admits a rational optimal solution $x$.
By monotonicity, we may assume that every job constraint is tight, so $\sum_{C\ni j}x_C=1$ for every job $j$.
Choose a positive integer $k$ such that every $kx_C$ is integral, and let $I_k$ consist of $k$ copies of every job and $km$ machines.
Using $kx_C$ copies of each configuration $C$ gives an integral assignment on at most $km$ machines.
Hence, $\OPT(I_k)\ge k\,\mathrm{LP}_{\mathrm{conf}}(I)$.
Moreover, LPT produces $k$ copies of its original load profile.
Inductively, before each batch of $k$ copies of an original job,
every load multiplicity is a multiple of $k$. Since the job has
positive size, LPT assigns its copies to $k$ distinct machines
of the current minimum load. This replicates the effect of
assigning the original job once.
Thus Theorem~\ref{thm:lpt} gives
\[k\,\mathrm{LPT}(I) =\mathrm{LPT}(I_k) \ge \frac{11}{12}\OPT(I_k) \ge \frac{11}{12}k\,\mathrm{LP}_{\mathrm{conf}}(I).\]
Since $\OPT(I)\ge\mathrm{LPT}(I)$, dividing by $k$ proves
the lower bound.

For the upper bound, consider four machines and eight jobs:
three of size $1/3$, three of size $1/2$, one of size $2/3$, and one of size $5/6$.
Their total size is $4$, but the machine containing the $5/6$-job cannot have load exactly $1$.
Hence $\OPT<4$, and since all loads are multiples of $1/6$, we have $\OPT\le23/6$.
Consider the fractional solution assigning total weight $1/2$ to each of the configurations $(5/6)$, $(1/3,5/6)$, and $(1/3,1/3,1/3)$, weight $1$ to $(1/3,2/3)$, and weight $3/2$ to $(1/2,1/2)$, with each weight distributed uniformly over job subsets having the indicated sizes.
This feasible solution has value $47/12$, giving a gap of $46/47$.
\end{proof}

\section{Concave Load Balancing and Return-Oblivious Algorithms} \label{sec:concave}

In \emph{concave load balancing}, each machine of load $L$ contributes $f(L)$, where $f:\R_{\geq 0}\to\R_{\geq 0}$ is a common nondecreasing concave return function.
The objective is to maximize $\sum_{i=1}^{m}f(L_i)$.
Early work with a common deadline $B>0$ is the special case $f(L)=\min\{L,B\}$.
For any fixed $B$, measuring processing times in units of $B$ gives the unit deadline used in the preceding sections.
In this section, we keep $B$ explicit because we evaluate the same assignment at different deadlines.

Recall that an algorithm is \emph{return-oblivious} if its assignment depends only on the processing times and the number of machines, without access to $f$.
For a randomized algorithm, this means that the distribution of its assignment is independent of $f$.

On the finite set of possible machine loads, a standard piecewise-linear
decomposition expresses $f$ as a constant plus a nonnegative linear
combination of the early-work functions $x\mapsto\min\{x,B\}$.
This yields the following transfer lemma.

\begin{lemma}\label{lem:concave_transfer}
Let $\alpha\in[0,1]$.
A return-oblivious algorithm that is an $\alpha$-approximation (or $\alpha$-competitive online) for early
work at every deadline $B>0$ retains the same $\alpha$ guarantee for
concave load balancing.
For randomized algorithms, both guarantees are interpreted in expectation.
\end{lemma}
\begin{proof}
Fix the processing times $p_1,\ldots,p_n$ and a nondecreasing concave return function $f$.
Let $0=t_0<t_1<\cdots<t_q = p([n])$ be the distinct subset sums of the processing times, so every possible machine load belongs to this set.
For $k\in[q]$, consider the slopes of $f$ between consecutive possible load values
\[s_k=\frac{f(t_k)-f(t_{k-1})}{t_k-t_{k-1}}, \qquad s_{q+1}=0.\]
Concavity and monotonicity give $s_1\ge\cdots\ge s_q\ge0$.
Consider the piecewise-linear decomposition of $f$ on these points; that is, for every $x\in\{t_0,\ldots,t_q\}$,
\[f(x)=f(0)+\sum_{k=1}^{q}(s_k-s_{k+1})\min\{x,t_k\}.\]
Fix an optimal assignment for $f$.
Since the algorithm is return-oblivious, it uses the same assignment
for every deadline and earns at least an $\alpha$ fraction of the fixed
optimal assignment's value under each capped objective.
Multiplying by $s_k-s_{k+1}$ and summing proves the claim, since
$f(0)\ge0$ and $\alpha\le1$.
By linearity of expectation, this extends to randomized algorithms.
\end{proof}

Both LPT and LS are return-oblivious.
Theorem~\ref{thm:lpt} and Lemma~\ref{lem:concave_transfer} therefore imply
that LPT is an $11/12$-approximation for concave load balancing.
Likewise, the known $3/4$ competitive guarantee for LS in early
work~\citep{Jiang2024Online} extends to this setting.

For every $m$ divisible by $3$, a fixed sum of two early work objectives suffices to rule out a competitive ratio above $8/9$, even for online algorithms that know the return function in advance.
\begin{theorem}\label{thm:concave_ub}
For concave load balancing, no online algorithm, even randomized, has competitive ratio above $8/9$ for every $m$ divisible by $3$ (and hence uniformly over $m$).
\end{theorem}
\begin{proof}
Fix the return function $f(x)=\min\{x,1\}+\min\{x,3\}$.
Consider two instances with a common prefix of $m$ unit jobs.
Instance $I_1$ stops here, while $I_2$ continues with $2m/3$ jobs of size $3$.
In $I_1$, assigning one unit job to each machine gives $\OPT_1=2m$,
which is optimal since $f(x)\le2x$.
In $I_2$, group the unit jobs in triples on $m/3$ machines and place
each size-$3$ job on a separate remaining machine.
Every machine then has load $3$, giving $\OPT_2=4m$,
which is optimal since $f(x)\le4$.

Let $e$ be the number of empty machines after the common prefix.
Since $f(0)=0$ and $f(x)\le x+1$, we have
$\ALG_1\le m+(m-e)=2m-e$.
In $I_2$, at least $m/3$ machines receive no size-$3$ job.
Choose any $m/3$ such machines.
At least $2m/3-e$ unit jobs lie outside them, so their total load
is at most $m/3+e$ and their contribution is at most $2m/3+e$.
Each remaining machine contributes at most $4$, giving
\[
    \ALG_2\le4\cdot\frac{2m}{3}+\frac{2m}{3}+e
    =\frac{10m}{3}+e.
\]

The distribution of $e$ is the same on both instances, since their
prefixes are identical.
Taking expectations gives
\[
    \frac{\E[\ALG_1]}{\OPT_1}
    \le 1-\frac{\E[e]}{2m},
    \qquad
    \frac{\E[\ALG_2]}{\OPT_2}
    \le \frac56+\frac{\E[e]}{4m}.
\]
Their weighted average therefore satisfies
\[
    \frac13\frac{\E[\ALG_1]}{\OPT_1}
    +\frac23\frac{\E[\ALG_2]}{\OPT_2}
    \le \frac89.
\]
Therefore, at least one of the two instances gives expected ratio at most $8/9$.
\end{proof}

Requiring the algorithm to be return-oblivious yields a stronger upper bound on the achievable competitive ratio.
\begin{theorem} \label{thm:oblivious_deterministic_ub}
For concave load balancing, no deterministic return-oblivious online algorithm can guarantee a competitive ratio above $3/4$ uniformly over $m$.
\end{theorem}
\begin{proof}
Consider two instances on two machines, both starting with two unit jobs.
Instance $I_1$ stops after these jobs and has return function $f_1(x)=\min\{x,1\}$, while $I_2$ continues with one job of size $2$ and has return function $f_2(x)=\min\{x,2\}$.
In $I_1$, assigning the two unit jobs to different machines gives
$\OPT_1=2$.
In $I_2$, assigning the two unit jobs together and the size-$2$ job
to the other machine gives $\OPT_2=4$.

A return-oblivious algorithm cannot distinguish these instances before
the third job arrives.
If it assigns the first two jobs to the same machine, its value on
$I_1$ is $1$, giving ratio $1/2$.
Otherwise, after the third job in $I_2$, its loads are $3$ and $1$,
so its value is $3$ and its ratio is $3/4$.
Every deterministic return-oblivious algorithm therefore has ratio
at most $3/4$ on one of these instances.
\end{proof}
Thus LS achieves the optimal uniform competitive ratio of $3/4$ in this class.

For two machines, we give a deterministic online algorithm that accesses $f$ and matches the best possible ratio of $\phi/2 \approx 0.809$, where $\phi=(1+\sqrt{5})/2$ is the golden ratio.
When a job of size $p$ arrives, let $x\geq y$ be the current machine loads.
The \emph{Golden Balancing} algorithm assigns the job to the more-loaded
machine if it remains a $\phi/2$-approximation against the natural fractional optimum, equivalently, if
\[f(x+p)+f(y)\geq \phi f\left(\frac{x+y+p}{2}\right),\]
and to the other machine otherwise.

\begin{theorem} \label{thm:golden_balancing}
Golden Balancing is $\phi/2$-competitive for concave load balancing on two identical machines.
\end{theorem}

To prove Theorem~\ref{thm:golden_balancing}, we first establish an invariant for the two machine loads.
\begin{lemma}\label{lem:golden_invariant}
At every step of Golden Balancing, the machine loads $x\geq y$ satisfy $f(x+y)\leq \phi f(x)$.
\end{lemma}
\begin{proof}
This holds initially.
If a job of size $p$ is assigned to the more-loaded machine, concavity gives
\[f(x+y+p)-f(x+p) \leq f(x+y)-f(x) \leq (\phi-1)f(x) \leq (\phi-1)f(x+p),\]
so the invariant is preserved.
Otherwise, nonnegativity and concavity imply
$f(x+y+p)\leq f(x+p)+f(y)$, and the assignment rule gives
\[
    f(x+y+p)
    <\phi f\left(\frac{x+y+p}{2}\right)
    \leq \phi f\bigl(\max\{x,y+p\}\bigr).
    \qedhere
\]
\end{proof}

\begin{proof}[Proof of Theorem~\ref{thm:golden_balancing}]
We prove the competitive guarantee by induction on the number of jobs.
The empty instance satisfies the claim.
Suppose that a job of size $p$ arrives when the loads are $x\geq y$.
Let $\ALG$ and $\OPT$ denote the algorithm's value and the optimal value
after this arrival, and let $\ALG'$ and $\OPT'$ denote their values before it.
By concavity, $\OPT\leq 2f\left(\frac{x+y+p}{2}\right)$.
If the job is assigned to the more-loaded machine, the assignment rule
immediately gives $\ALG\geq \frac{\phi}{2}\OPT$.
Hence assume that it is assigned to the less-loaded machine.

If $p\leq x-y$, the resulting loads are $x\geq y+p$.
If an optimal schedule has a machine load below $y+p$, our schedule is
more balanced and therefore also optimal by concavity.
Otherwise, both optimal loads are at least $y+p$.
Removing the new job from an optimal schedule then decreases its value
by at most $f(y+p)-f(y)$, by concavity.
Thus $\OPT\leq\OPT'+f(y+p)-f(y)$, and the induction hypothesis gives
\[
    \ALG=\ALG'+f(y+p)-f(y)
    \geq \frac{\phi}{2}\OPT'+f(y+p)-f(y)
    \geq \frac{\phi}{2}\OPT,
\]
where the last inequality uses $f(y+p) \geq f(y)$ and $\phi/2\leq1$.

If $x-y<p\leq x+y$, both $x+y$ and $y+p$ are at least $(x+y+p)/2$.
Using Lemma~\ref{lem:golden_invariant} and $1+1/\phi=\phi$, we obtain
\[
    \ALG=f(x)+f(y+p)
    \geq \frac{1}{\phi}f(x+y)+f(y+p)
    \geq \phi f\left(\frac{x+y+p}{2}\right)
    \geq \frac{\phi}{2}\OPT.
\]

Finally, suppose that $p>x+y$.
Every schedule has a machine load at least $p$, so assigning the new job
alone and all earlier jobs to the other machine gives the most balanced
possible loads and is optimal by concavity.
Hence $\OPT=f(x+y)+f(p)$.
Using Lemma~\ref{lem:golden_invariant}, monotonicity, and $f(p)\geq f(x+y)$,
\[
    \ALG=f(x)+f(y+p)
    \geq \frac{1}{\phi}f(x+y)+f(p)
    \geq \frac{\phi}{2}\bigl(f(x+y)+f(p)\bigr)
    =\frac{\phi}{2}\OPT.
    \qedhere
\]
\end{proof}

    \section*{AI Disclosure}
GPT-6 Astra was used during the research process to explore and rule out several candidate online algorithms and to develop proofs through iterative exchanges with the authors.
For Theorem~\ref{thm:17_20}, it also suggested the algorithmic idea of grouping jobs of similar sizes on the same machine and provided an initial draft of the proof.
The authors take full responsibility for the correctness and originality of the results and the final manuscript.

\bibliographystyle{plainnat}
\bibliography{refs}

\end{document}